\documentclass[11pt,letterpaper]{article}
\usepackage[margin=0.85in,headheight=14pt]{geometry}
\usepackage{amsmath,amssymb}
\usepackage{fontspec}
\usepackage{unicode-math}
\usepackage{graphicx,booktabs,makecell,caption,float,adjustbox,placeins}
\usepackage{microtype}
\usepackage[hidelinks]{hyperref}
\usepackage{fancyhdr}
\usepackage{titlesec}
\usepackage{needspace}
\usepackage{enumitem}
\titleformat{\section}{\large\bfseries}{\thesection.}{0.33em}{}
\titleformat{\subsection}{\normalsize\bfseries}{\thesubsection.}{0.33em}{}
\titlespacing*{\section}{0pt}{14pt}{6pt}
\titlespacing*{\subsection}{0pt}{11pt}{4pt}
\begin{document}
\begin{center}
{\Large\bfseries Accelerating polymer self-consistent field theory iteration with a Fourier neural operator\par}
\vspace{10pt}
Yongjin Lee$^{1}$, Jaeup U. Kim$^{1,*}$, and Daeseong Yong$^{2,*}$\par
\vspace{6pt}
{\small $^{1}$Department of Physics, Ulsan National Institute of Science and Technology (UNIST), Ulsan 44919, Republic of Korea\par}
{\small $^{2}$Center for AI and Natural Sciences, Korea Institute for Advanced Study (KIAS), Seoul 02455, Republic of Korea\par}
\vspace{4pt}
{\small $^{*}$Corresponding authors: jukim@unist.ac.kr; yongdd@kias.re.kr\par}
\end{center}

\section*{Abstract}\label{abstract}

Self-consistent field theory (SCFT) is a standard tool for studying ordered block copolymer phases, but locating its saddle points requires repeated, expensive chain propagator calculations. We accelerate this search with a Fourier neural operator (FNO) that proposes field updates at each iteration while retaining the numerical evaluation of the SCFT residual.
In this work, we train a single FNO for five morphologies of AB diblock copolymer melts: lamellae, cylinders, the gyroid, body-centered cubic (BCC), and face-centered cubic (FCC) phases. Training examples include perturbed saddle points, saddle points transferred from other reference solutions of the same morphology, and states generated by the network’s own iterations.
The network shares Fourier weights among modes related by reflections and permutations of the spatial axis. Regression targets are gauge-fixed to remove components along local translation modes.
Without training on the network's self-generated states, SCFT iterations almost always stall above the convergence tolerance; with such training, all 279 fixed-box validation runs converge without Anderson Mixing.
Starting from perturbed reference solutions, our network with conventional Anderson mixing as a fallback achieves per-morphology median wall-time speedups of 4.4--6.1\(\times\) in fixed-box calculations and 2.7--4.5\(\times\) when box lengths are relaxed. Starting from neighboring converged saddle points gives speedups of 1.3--3.2\(\times\). We further find that the same trained network retains its ability to accelerate iterations at grid resolutions not used during training.
These results suggest that learning how to reach a self-consistent solution, rather than approximating the equations that define it, offers a general strategy for accelerating numerical solvers in physics.

\section{Introduction}\label{introduction}

A polymer is a long molecule built from repeating units called monomers. In an AB diblock copolymer, a sequence of A monomers is covalently joined to a chemically distinct sequence of B monomers. When contacts between A and B are energetically unfavorable, the two blocks tend to segregate, but their linkage limits the separation to the scale of the chains. A melt of such molecules can therefore assemble into periodic arrangements of A-rich and B-rich domains, including alternating layers, arrays of cylinders or spheres, and interwoven networks. Which structure is favored depends on the relative lengths of the blocks and the strength of their interactions \cite{94Matsen_Schick_PRL,02Matsen_JPhysCondensMatter}.

Self-consistent field theory (SCFT) provides a way to predict the preferred structure by comparing the free energies of competing morphologies \cite{94Matsen_Schick_PRL,02Matsen_JPhysCondensMatter}. In SCFT, each chain experiences spatially varying potential fields that represent its interactions with the surrounding melt. A trial set of fields determines the local monomer concentrations, which in turn determine the fields acting on the chain. Finding a self-consistent solution, a saddle point of the field Hamiltonian, thus requires updating the fields iteratively. Anderson mixing (AM) is a widely used scheme that draws the next trial fields on previous iterations to accelerate this search \cite{09Matsen_EPJE,11Stasiak_Matsen_EPJE}. Most of the cost of each iteration comes from solving the modified diffusion equations for the chain propagators needed to calculate the concentrations \cite{25Yong_Kim_JCTC}. Reducing the number of iterations is especially valuable in a parameter scan, where several candidate morphologies may need to be evaluated at each composition and interaction strength.

Neural networks have been used both to explore which structures block copolymers form and to accelerate the calculations used to find them. Previous approaches include learning effective Hamiltonians and saddle-point density fields \cite{21Xuan_Fredrickson_JComputPhys,23Xuan_Fredrickson_JCP}, predicting monomer concentrations from potential fields \cite{25Pert_Rotskoff_JCTC,25Zhao_Riggleman_JCP}, and estimating partial saddle points for subsequent numerical relaxation \cite{26Chen_Fredrickson_JCP}. Neural networks have also been used to solve the coupled propagator and self-consistency equations \cite{18Wei_Chen_PRE,22Lin_Yu_PRE}. Generative networks have been used to propose initial fields for SCFT searches for new network phases \cite{23Chen_Dorfman_PNAS}, while other models predict equilibrium structures from early SCFT iterates \cite{25Wang_Zhang_JCP}.  In our earlier work, we introduced a neural network that proposes pressure field corrections at each iteration in Langevin field-theoretic simulations, achieving a sixfold speedup over AM \cite{22Yong_Kim_Macromolecules}.

In this work, we train a single Fourier neural operator (FNO) \cite{21Li_Anandkumar_ICLR} to update both monomer fields across five ordered diblock morphologies. As in our earlier works, the network proposes a correction at each iteration, and a numerical propagator solve evaluates the SCFT residual using the same convergence criterion as conventional AM. To train the network for repeated field updates, we supplement stored examples with field configurations generated by its own iterations. The network shares Fourier weights among modes related by permutations and reflections of the grid axes \cite{23Helwig_Ji_ICML}. We also gauge-fix the target corrections by projecting out components along local translation modes. With AM as a fallback when neural updates become slow, the method achieves per-morphology median wall-time speedups over tuned AM of 4.4–6.1× in fixed boxes and 2.7–4.5× when box lengths are relaxed, starting from perturbed reference solutions. The same trained network also accelerates calculations on coarser and finer grids without retraining.

\section{Methods}\label{methods}

\subsection{Self-consistent field theory and iterative updates}\label{self-consistent-field-theory-and-updates}

We consider an incompressible melt of \(n\) continuous Gaussian AB diblock chains in a periodic orthorhombic box with edge lengths \(L_a\), where \(a\in\{x,y,z\}\), and volume \(V\). Each chain contains \(N\) segments of equal statistical length \(b\), with A-block fraction \(f\). The segment number density is \(\rho_0\), so that \(n=\rho_0V/N\) and \(1/\rho_0\) is the segment volume. A and B segments interact through the Flory--Huggins parameter \(\chi\). We use the unperturbed end-to-end distance \(R_0=bN^{1/2}\) as the unit of length and a \(64^3\) spatial grid unless otherwise stated.

For the monomer potential fields \(w=(w_A,w_B)\), the forward chain propagator \(q(\mathbf r,s)\) satisfies

\begin{equation}
\frac{\partial q(\mathbf r,s)}{\partial s}
=\frac{b^2N}{6}\nabla^2q(\mathbf r,s)-w(\mathbf r,s)q(\mathbf r,s),
\qquad q(\mathbf r,0)=1.
\label{eq:propagator}
\end{equation}

The scaled contour coordinate is \(s\in[0,1]\), with \(w(\mathbf r,s)=w_A(\mathbf r)\) for \(s<f\) and \(w_B(\mathbf r)\) for \(s>f\). The backward propagator \(q^\dagger\) starts from the B end. It has the same initial condition and satisfies Eq.~\eqref{eq:propagator} with \(w(\mathbf r,1-s)\) in place of \(w(\mathbf r,s)\). The block concentrations are

\begin{equation}
\phi_K(\mathbf r)=\frac{1}{Q}\int_{I_K}ds\,q(\mathbf r,s)q^\dagger(\mathbf r,1-s),
\qquad K\in\{A,B\},
\label{eq:block-concentrations}
\end{equation}

where \(I_A=[0,f]\), \(I_B=[f,1]\), and

\begin{equation}
Q=\frac{1}{V}\int d\mathbf r\,q(\mathbf r,1)
\label{eq:partition-function}
\end{equation}

is the single-chain partition function. The free energy per chain, in units of \(k_BT\), is

\begin{equation}
\frac{F}{nk_BT}=-\ln Q+\frac{1}{V}\int d\mathbf r\,
\left[\chi N\phi_A\phi_B-w_A\phi_A-w_B\phi_B\right].
\label{eq:free-energy}
\end{equation}

At a self-consistent saddle point,

\begin{equation}
w_A=\chi N\phi_B+\xi,\qquad w_B=\chi N\phi_A+\xi,
\label{eq:self-consistency}
\end{equation}

where the pressure field \(\xi(\mathbf r)\) enforces incompressibility, \(\phi_A+\phi_B=1\).

For a field that is not yet self-consistent, we quantify the violation of these conditions by the residual \cite{09Matsen_EPJE,11Stasiak_Matsen_EPJE,17Arora_Dorfman_JCP}:

\begin{equation}
w_{\mathrm{diff},A}=\chi N\phi_B+\xi-w_A,\qquad
w_{\mathrm{diff},B}=\chi N\phi_A+\xi-w_B.
\label{eq:residual}
\end{equation}

Here the concentrations are calculated at the current fields and \(\xi=(w_A+w_B-\chi N)/2\). Before mean subtraction, the two residual components sum to \(\chi N(\phi_A+\phi_B-1)\), so the residual also measures the incompressibility error. We subtract the spatial mean of each residual component and recenter each monomer field after every update. Adding a constant to either monomer field does not change the concentrations, free energy, or stress. The mean-subtraction convention fixes these additive freedoms; Eq.~\eqref{eq:self-consistency} then holds up to a constant in each component. This additive convention is distinct from the translational gauge projection introduced in Sec.~\ref{training-data-and-gauge-fixed-targets}.

The convergence measure is

\begin{equation}
\epsilon=\left[\frac{\sum_K\langle w_{\mathrm{diff},K}^2\rangle}
{\sum_K\langle w_K^2\rangle}\right]^{1/2},
\label{eq:error-level}
\end{equation}

where \(\langle\cdot\rangle\) denotes a spatial mean and the sum runs over A and B. The fields are considered converged when \(\epsilon<10^{-6}\).

AM constructs an update from a history of field--residual pairs and acts as an adaptive quasi-Newton scheme. The network instead predicts a correction from the current state:

\begin{equation}
w^{(i+1)}=w^{(i)}
+\Delta w\left(w^{(i)},w_{\mathrm{diff}}^{(i)}\right)
\label{eq:neural-update}
\end{equation}

The update also depends on \(f\), \(\chi N\), and the box lengths through the inputs defined in Sec.~\ref{network-architecture}, but does not rely on iteration history. In either method, a field update requires one residual evaluation followed by the update calculation itself. A residual evaluation involves solving the propagator equations and computing the concentrations. We refer to this operation as one \emph{propagator solve}, or simply one \emph{solve}. It is performed using a fourth-order pseudospectral scheme with a nominal contour step \(\Delta s=1/100\) \cite{02Rasmussen_Kalosakas_JPolymSciB,08Ranjan_Morse_Macromolecules}. The implementation is built on our open-source polymer field theory library \cite{21Yong_GitHub}.

For variable-cell calculations, the box lengths are also relaxed to satisfy the zero-stress condition \cite{03Tyler_Morse_Macromolecules}. At a saddle point, the stress is the derivative of the dimensionless free energy per chain with respect to each box length and can be written as

\begin{equation}
\sigma_{a}
= \frac{\partial}{\partial L_a} \left(\frac{F}{nk_BT}\right)
=-\frac{1}{Q}\frac{\partial Q}{\partial L_a}.
\label{eq:stress}
\end{equation}

The relaxed directions are the layer normal for lamellae, the two directions perpendicular to the cylinder axis, and all three directions for the cubic morphologies.

For variable-cell calculations, the network predicts only the field updates, while the box lengths are adjusted separately using a conventional stress step:

\begin{equation}
L_a\leftarrow L_a\exp(-Cd_a\sigma_{a}).
\label{eq:box-update}
\end{equation}

Here \(C\) is a morphology-dependent gain, and \(d_a\leq1\) controls the step size along each axis. The box update is applied only after the field error falls below a specified threshold. Details of the update parameters and conditions are provided in Sec.~S4 of the Supplemental Material.

Variable-cell AM instead treats the relaxed box lengths as additional components of the Anderson-mixed vector, with the negative stress as their residual, so the box lengths are updated by the same history-based scheme as the fields. This AM procedure is used for the conventional baseline and after the handoff from the network to AM.

\subsection{Training data and gauge-fixed targets}\label{training-data-and-gauge-fixed-targets}

For supervised training, we need field configurations and their corresponding corrections toward known saddle points. We generate these states by perturbing converged saddle-point fields and use the correction back to the corresponding reference as the target. We use 93 \emph{systems}, each defined by a morphology and a point $(f,\chi N)$ in the composition--segregation plane. The five morphologies are lamellae, cylinders, the gyroid, and BCC and FCC spheres, with 13 to 21 systems each.

For each system, we use variable-cell Anderson mixing (AM) \cite{17Arora_Dorfman_JCP} to relax the fields and box lengths simultaneously, starting from an ordered seed field built from the lowest-order cosine modes of the morphology. The calculation proceeds until the residual-based error level $\epsilon$ falls below $10^{-8}$. This yields the equilibrium saddle-point fields and box lengths. The reference box contains one lamellar period, two cylinders in a rectangular cell of the hexagonal lattice with side ratio $\sqrt{3}$, one cubic unit cell of the gyroid, or one conventional cubic cell with two BCC or four FCC spheres. Directions along which the reference structure is uniform remain fixed: for lamellae, the two in-plane lengths are $1.6R_0$, and for cylinders, the axial length is $1.8R_0$. Representative structures of the five morphologies are shown in Fig.~S1 of the Supplemental Material.

\begin{figure}[H]
\centering
\includegraphics[width=1.000\linewidth]{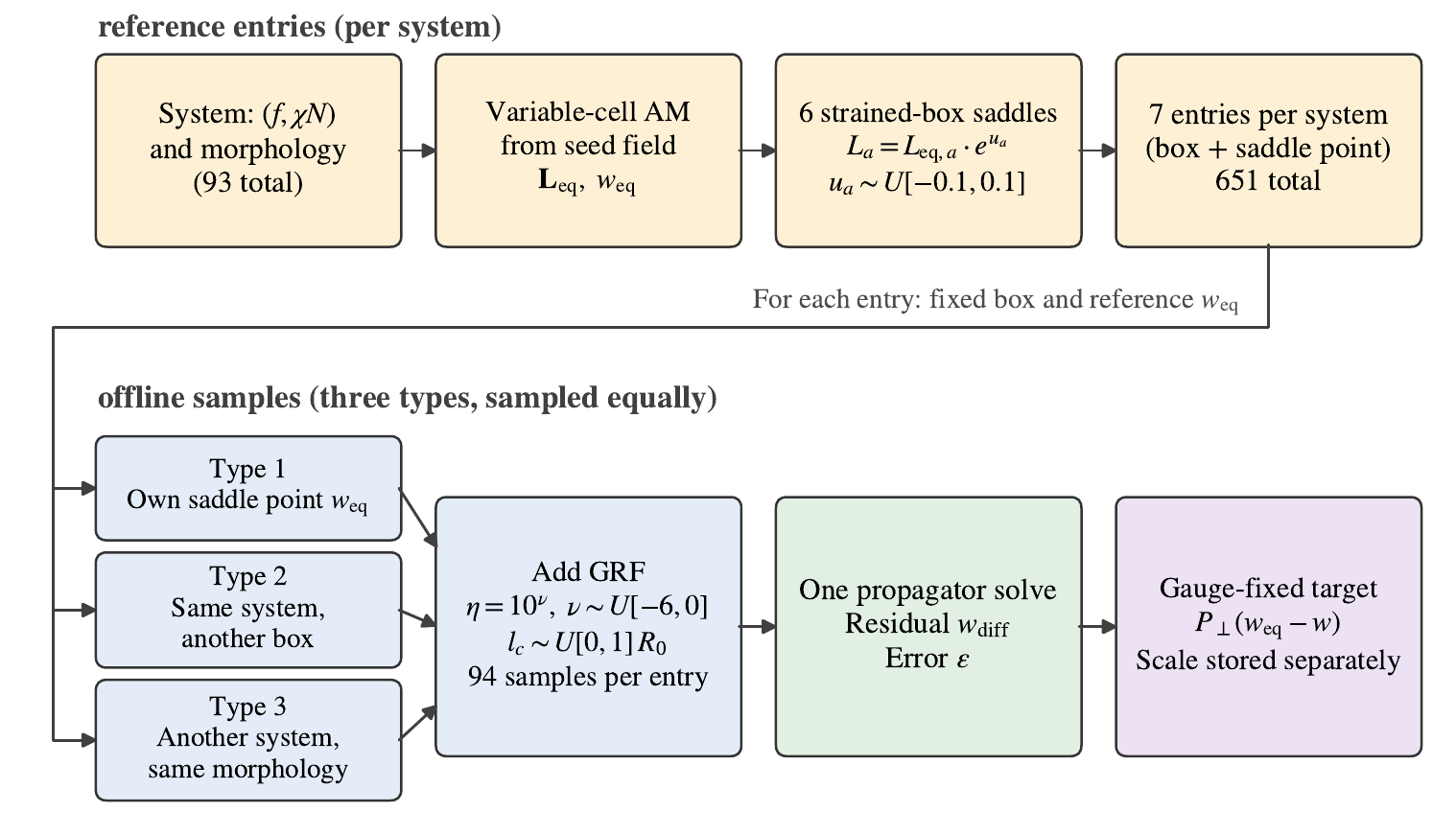}
\caption{Construction of the offline training data. The upper row shows the generation of reference saddle points in equilibrium and strained boxes. The lower part shows the three types of starting fields, the added GRF perturbations, and the residuals and gauge-fixed target corrections used for training.}
\label{fig:training-data}
\end{figure}

To train the network for variable-cell calculations, we also need reference saddle-point fields at box lengths away from equilibrium. For each system, we therefore construct six strained boxes by multiplying each relaxable length of the equilibrium box by $e^{u_a}$, where $u_a$ are independently drawn from the uniform distribution $U[-0.1,0.1]$. In each strained box, we perform fixed-box AM until $\epsilon<10^{-8}$, using the fields in the equilibrium box as the initial guess, and verify that the converged fields retain the morphology. Together with the equilibrium solution, these give seven \emph{reference entries} per system, 651 in total. Each entry consists of a box and the saddle-point fields obtained in that box (Fig.~\ref{fig:training-data}). Throughout this paper, $w_{\mathrm{eq}}$ denotes the saddle-point fields of the entry under consideration, in its own box, whereas $\mathbf{L}_{\mathrm{eq}}$ denotes the equilibrium box lengths of the corresponding system.

We construct training samples to represent two forms of field error: random perturbations of the fields throughout the simulation box and changes in interface position and shape. The latter arise when a converged field is transferred to another box or parameter value; such interface changes can lie along soft directions of the saddle point, so that the residual remains small even when the field differs appreciably from the target saddle point. To represent both forms of error, we use three types of starting fields.

\textbf{Type 1: perturbed reference fields.} We add an independent Gaussian random field (GRF) to each monomer field of the target entry. Each realization is rescaled to a standard deviation $\eta=10^{\nu}$, where $\nu\sim U[-6,0]$, and has a correlation length $l_c\sim U[0,1]R_0$. The perturbations range from nearly white noise to smooth fields.

\textbf{Type 2: fields transferred between boxes of the same system.} We take the saddle-point fields from one of the other six reference entries of the same system, place them in the target box, and add a GRF drawn as in Type~1. These samples represent the field mismatch caused by changing the box lengths while keeping $(f,\chi N)$ and the morphology unchanged.

\textbf{Type 3: fields transferred between systems of the same morphology.} We take the saddle-point fields from another training system of the same morphology, selected uniformly over the other systems and their seven boxes, place them in the target box, and add a GRF drawn as in Type~1. These samples represent continuation from a neighboring or more distant point in the $(f,\chi N)$ plane.

For all three types, the residual is evaluated using the target entry's parameters and box, and the correction is defined relative to that entry's own $w_{\mathrm{eq}}$. One propagator solve per sample yields the residual $w_{\mathrm{diff}}$ and error level $\epsilon$.
Each entry contributes 47 Type~1 samples and 47 samples of Type~2 and Type~3 combined, about one third of the latter being Type~2. The 651 entries therefore yield $651\times94=61{,}194$ stored samples. During training, the three types are sampled equally, regardless of their stored frequencies. Figure~\ref{fig:training-data} illustrates the construction schematically.

The regression target is the correction toward the saddle-point fields $w_{\mathrm{eq}}$ of the entry, $w_{\mathrm{eq}}-w$, after \emph{gauge fixing}. In a periodic system, rigid translations represent the same physical structure \cite{24Kim_Willis_Macromolecules}. Accordingly, translations by integer numbers of grid points leave the residual error level unchanged, whereas fractional-grid translations can introduce discretization errors.
For the stored samples, the translation component is small because the reference fields of a given morphology are generated from the same ordered seed and retain its position on the grid. During repeated neural updates, however, small translational drifts can accumulate and dominate the difference from the stored reference. We therefore remove the components along the local translation modes $g^{(a)}=\partial_a w_{\mathrm{eq}}$, with $a\in\{x,y,z\}$ and use the resulting gauge-fixed correction as the regression target:

\begin{equation}
P_{\perp}(w_{\mathrm{eq}}-w)=(w_{\mathrm{eq}}-w)-\sum_a\delta_a g^{(a)}.
\label{eq:gauge-projection}
\end{equation}

Here $P_{\perp}$ denotes the projection onto the subspace orthogonal to the local translation modes, and the coefficients $\delta_a$ are determined by least-squares fitting over both monomer fields and all grid points. The spatial mean of each projected target component is then subtracted. This is a local, first-order projection, not an alignment under arbitrary finite translations. Section~S1 of the Supplemental Material gives the full construction, and Sec.~S5 reports a comparison without the projection.

\subsection{Network architecture}\label{network-architecture}

Our network takes four spatial fields and ten conditioning scalars as input:

\begin{equation}
\begin{aligned}
\text{spatial inputs:}&\quad w_A,\ w_B,\ w_{\mathrm{diff},A},\ w_{\mathrm{diff},B},\\
\text{conditioning:}&\quad(f,\chi N,\bar{L},L_q,L_g,\ln\epsilon,\ln\sigma_A,\ln\sigma_B,\ln s_A,\ln s_B).
\end{aligned}
\label{eq:network-inputs}
\end{equation}

Here  \(\sigma_K\) and \(s_K\) are the standard deviations of \(w_K\) and \(w_{\mathrm{diff},K}\), separately. The three quantities \(\bar{L}\), \(L_q\), and \(L_g\) are the arithmetic, quadratic, and geometric means of the box lengths. They determine the three lengths without assigning them to particular axes. Each spatial input is divided by its own standard deviation, and the logarithms of these standard deviations are supplied separately as conditioning scalars.

\begin{figure}[htbp]
\centering
\includegraphics[width=1.000\linewidth]{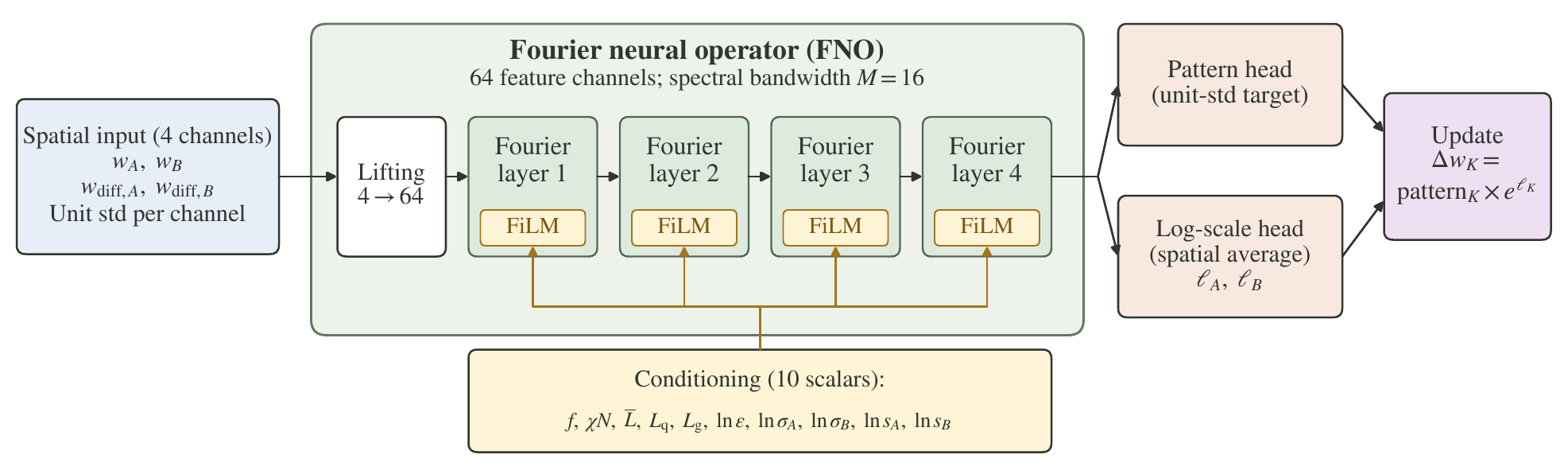}
\caption{FNO architecture for predicting field corrections. The four spatial inputs are processed by Fourier layers, while the ten conditioning scalars modulate the feature channels through FiLM. Two output heads predict the spatial pattern and logarithmic scale, which are combined to form the field update in Eq.~\eqref{eq:output-correction}.}
\label{fig:architecture}
\end{figure}

The four spatial input fields are processed by an FNO, while the ten conditioning scalars are incorporated through feature-wise linear modulation (FiLM) \cite{18Perez_Courville_AAAI}. In the FNO, a pointwise linear layer first expands the four input fields to 64 feature channels, followed by four Fourier layers. Each layer transforms the features to Fourier space and retains only modes with integer wavenumbers \(|k_a|<M\) along each axis, where the spectral bandwidth \(M\) is set to 16. A learned weight matrix is then applied to the feature coefficients at each retained mode. After an inverse Fourier transform, the result is added to a pointwise linear transformation of the layer input. The combined features are then normalized to zero spatial mean and unit variance in each channel.
FiLM uses the conditioning scalars to determine a separate affine transformation for each feature channel and applies it uniformly across the spatial grid. This modulation is incorporated into every Fourier layer, followed by a GELU activation \cite{16Hendrycks_Gimpel_arXiv}. The architecture is summarized in Fig.~\ref{fig:architecture}.

We constrain the Fourier weight matrices to respect permutations and reflections of the three grid axes. These transformations group the integer wavevectors into \emph{orbits}, each uniquely labeled by the sorted absolute values of its components, \(\operatorname{sort}(|k_x|,|k_y|,|k_z|)\). All modes in the same orbit share one real base weight matrix. When the spatial fields are transformed by these operations and the box lengths are permuted accordingly, the field update map is equivariant under all 48 octahedral transformations, even for orthorhombic boxes.
This construction reduces the network's parameter count by approximately a factor of forty. Further details are given in Section~S2 of the Supplemental Material.

The network has two output heads. The first predicts a spatial pattern for each monomer species. The second averages the final feature channels over the spatial grid and predicts a log-scale scalar \(\ell_K\) for each species \(K\in\{A,B\}\). This separation allows the network to represent corrections whose characteristic magnitudes range from approximately \(10^{-8}\) near convergence to \(10\) far from convergence. The two predictions are combined to give the field update:

\begin{equation}
\Delta w_K=\operatorname{pattern}_K \cdot e^{\ell_K}.
\label{eq:output-correction}
\end{equation}

\subsection{Offline and on-policy training}\label{offline-and-on-policy-training}

Let \(t_K\) be component \(K\) of the gauge-fixed correction in Eq.~\eqref{eq:gauge-projection}. We define the target scale and pattern by \(s_K^{\mathrm{target}}=\operatorname{std}(t_K)\) and \(p_K^{\mathrm{target}}=t_K/s_K^{\mathrm{target}}\). For one training state, the loss is

\begin{equation}
\mathcal L=\sum_K\left[\left\langle(p_K^{\mathrm{pred}}-p_K^{\mathrm{target}})^2\right\rangle
+H_1\!\left(\ell_K-\ln s_K^{\mathrm{target}}\right)\right].
\label{eq:training-loss}
\end{equation}

The first term is the mean squared error of the normalized target pattern. The second is a Huber loss with unit transition point; it limits the derivative with respect to the log-scale error to unit magnitude. Only the target pattern is normalized; no normalization is imposed on the predicted pattern.

Training has two stages. The first stage, offline pre-training uses the stored dataset and runs 10,000 Adam optimizer steps \cite{15Kingma_Ba_ICLR}. At each step, a minibatch of 16 samples is drawn, with each of the three sample types selected with probability \(1/3\). The initial learning rate is \(10^{-3}\) and decays by a cosine schedule to 5\% of that value. The second stage, combined training starts from these weights and runs another 10,000 optimizer steps, beginning at \(10^{-4}\) with the same relative decay. Each step in the second stage uses eight stored samples, drawn in the same way, together with on-policy rollout examples.

A rollout is a sequence generated by applying the current network repeatedly. During repeated neural updates, the network can encounter field configurations that differ from those in the offline training data. Training on rollout states allows the network to learn corrections for the states it actually visits during iteration \cite{11Ross_Bagnell_AISTATS}.
Each rollout draws a reference entry and selects one of the three types of starting fields described in Sec.~\ref{training-data-and-gauge-fixed-targets}, with equal probability. A fresh GRF is added to the starting fields in the box of the selected entry, with \(\eta=10^\nu\), \(\nu\sim U[-3,0]\), and \(l_c\sim U[0,1]R_0\). The network is then applied ten times in succession, generating the sequence of fields \(w^{(0)}\rightarrow w^{(1)}\rightarrow\cdots\rightarrow w^{(10)}\).
The ten pre-update fields \(w^{(0)},\ldots,w^{(9)}\) are treated as separate supervised training samples. For each state, one propagator solve provides the residual, and the reference saddle point of the selected entry provides the gauge-fixed correction target.

During the second training stage, each optimizer step uses eight stored offline samples and four such rollouts. The optimizer then updates the network using an equally weighted average of the mean offline and rollout losses. Additional training and implementation details are provided in Sec.~S6 and Fig.~S3 of the Supplemental Material.

We train three networks with this two-stage procedure. They differ only in their random seeds: the offline samples are shared, but the rollouts differ because each network generates them with its own current weights. We call the networks trained through both stages the \emph{final networks}. As a control for the number of optimizer steps, we also continue training each of the three pretrained networks for another 10,000 steps using only offline minibatches, without rollouts. We call these the \emph{offline-extended networks}.

\subsection{Validation and matched benchmarks}\label{validation-and-matched-benchmarks}

The validation set contains 31 systems: five each for lamellae, cylinders, and the gyroid, and eight each for BCC and FCC. The fixed-box benchmark uses all 31 systems, while the variable-cell benchmark uses the 23 systems excluding FCC because its cubic cell is metastable against a tetragonal distortion. The validation \((f,\chi N)\) coordinates lie between the training systems of the same morphology, so the benchmarks test interpolation within the training parameter range. Figure~\ref{fig:validation-speedups} shows the training and validation coordinates.

The reference fields and equilibrium box lengths are obtained using variable-cell AM, as for the training systems. For each validation system, three initial field configurations are generated by adding independently drawn GRFs with \(\eta=1\) and \(l_c=0.6R_0\) to the reference fields, giving starting error levels of order one. We refer to these initial conditions as GRF starts. For variable-cell calculations, the initial box lengths are also perturbed along the relaxable axes as \(L_a=L_{\mathrm{eq},a}e^{u_a}\), with \(u_a\sim U[-0.05,0.05]\). Within each benchmark, the same initial conditions are used for AM and all three trained networks.

We evaluate the trained networks using three iteration schemes: the network alone, conventional AM, and a hybrid of the two. In the hybrid scheme, the network initially updates the fields, and AM takes over when neural convergence becomes too slow. Fixed-box convergence requires \(\epsilon<10^{-6}\), while variable-cell convergence additionally requires \(\max_a|R_0\sigma_{a}|<10^{-5}\) over the relaxed directions. Each residual evaluation, including the final convergence check, counts as one solve. The network-only evaluation is limited to 200 updates, while the matched benchmarks of AM and the hybrid are limited to 2200 updates in total, with at most 200 neural updates in the hybrid.

For neural updates at a fixed box, we estimate the mean contraction factor for the error over the most recent \(m\) updates:

\begin{equation}
r_{\mathrm{NN},i}=(\epsilon_i/\epsilon_{i-m})^{1/m},
\qquad m=\min(i,5).
\label{eq:contraction-factor}
\end{equation}

The field updates switch from the network to AM with a fresh history when \(r_{\mathrm{NN},i}>0.91\), or after 200 neural updates. If the handoff occurs within the first four neural updates, those updates are discarded and AM restarts from the initial state. Otherwise, AM continues from the current state.
In variable-cell calculations, the contraction history is reset after each box update, so the handoff criterion is evaluated only between updates at unchanged box lengths. The 200 update limit still applies.

To assess computational performance, the three trained networks are evaluated and compared with tuned AM on the same GPU for each initial condition. For each validation system, we tune AM on the first GRF start by varying the mixing strength and history depth, as well as the history activation threshold for variable-cell calculations. Among the settings that lead to convergence, we select the one with the shortest iteration time and use it for all three starts and for the AM stage of the hybrid iteration. We measure only the iteration time, excluding setup, GPU warm-up, and AM tuning. Each timed run is repeated three times, and the median iteration time is used for comparison.

Wall-time speedups are calculated from the ratios of the median iteration times of matched AM and hybrid runs. These ratios are aggregated by successive medians over initial conditions, trained networks, and validation systems to obtain the per-morphology speedups. Reductions in propagator solves are calculated in the same way. Additional timing and  details of AM parameter tuning are provided in Sec.~S4 of the Supplemental Material.

\section{Results}\label{results}

\subsection{Offline-only versus On-policy rollout training}\label{Offline-only-versus-on-policy-rollout-training}

We compare three training variants: offline-only, offline-extended, and final networks. For each variant, the three trained networks are evaluated without AM on 31 validation systems in fixed boxes, each with three different GRF-perturbed initial field configurations, giving 279 runs per variant.

Table~\ref{tab:training-variants} summarizes the network-alone convergence results for the three training variants. With offline only networks, none of the 279 runs reaches \(\epsilon<10^{-6}\) within 200 updates; the error plateaus above the tolerance, with a median minimum value of \(6.7\times10^{-6}\). The offline-extended networks, trained for another 10,000 steps without rollouts, converge in only one of 279 runs; the remaining runs plateau above the tolerance, with a median minimum error of \(3.9\times10^{-6}\). In contrast, the final networks trained with on-policy rollouts converge in all 279 runs, with a median of 13 updates. These results clearly show that additional offline optimization alone does not resolve the convergence stalls, whereas on-policy rollout training does so under the tested protocol.

\begin{table}[htbp]
\caption{Convergence results for three training variants in fixed boxes}
\label{tab:training-variants}
\centering
\small
\setlength{\tabcolsep}{5pt}
\renewcommand{\arraystretch}{1.14}
\begin{adjustbox}{max width=\linewidth}
\begin{tabular}{lrrrrrr}
\toprule
Morphology & \makecell{Offline only\\converged} & \makecell{Median\\updates} & \makecell{Offline extended\\converged} & \makecell{Median\\updates} & \makecell{Final\\converged} & \makecell{Median\\updates} \\
\midrule
Lamellae & 0/45 & --- & 0/45 & --- & 45/45 & 12 \\
Cylinder & 0/45 & --- & 1/45 & 193 & 45/45 & 14 \\
Gyroid & 0/45 & --- & 0/45 & --- & 45/45 & 15 \\
BCC & 0/72 & --- & 0/72 & --- & 72/72 & 11 \\
FCC & 0/72 & --- & 0/72 & --- & 72/72 & 11 \\
\midrule
All & 0/279 & --- & 1/279 & 193 & 279/279 & 13 \\
\bottomrule
\end{tabular}
\end{adjustbox}
\end{table}

\subsection{Fixed-box hybrid performance for different initial field}\label{fixed-box-hybrid-performance-for-different-initial-field}

\begin{figure}[htbp]
\centering
\includegraphics[width=1.000\linewidth]{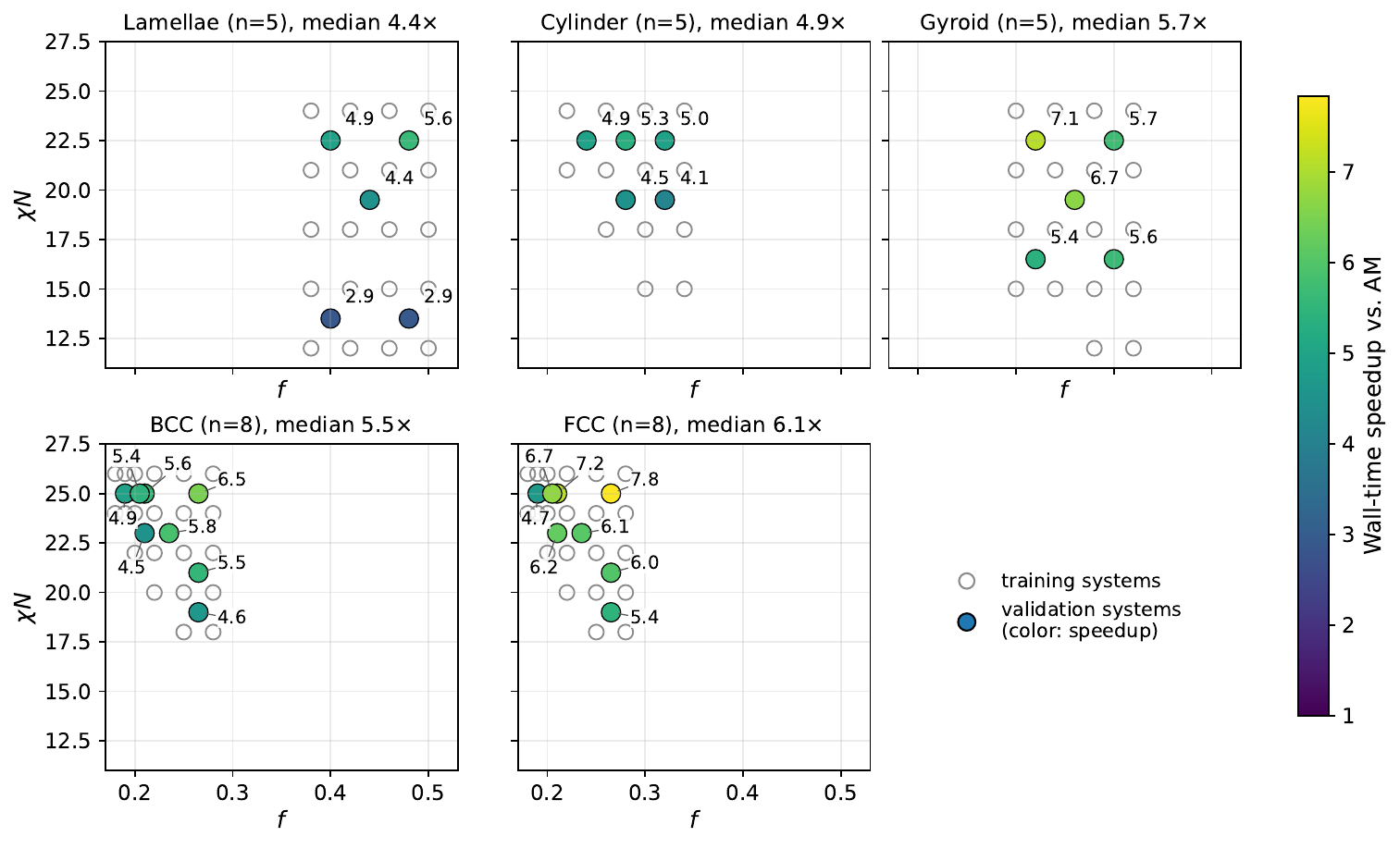}
\caption{Training and validation systems in \((f,\chi N)\) plane, with fixed-box hybrid wall-time speedups.}
\label{fig:validation-speedups}
\end{figure}

\begin{figure}[htbp]
\centering
\includegraphics[width=1.000\linewidth]{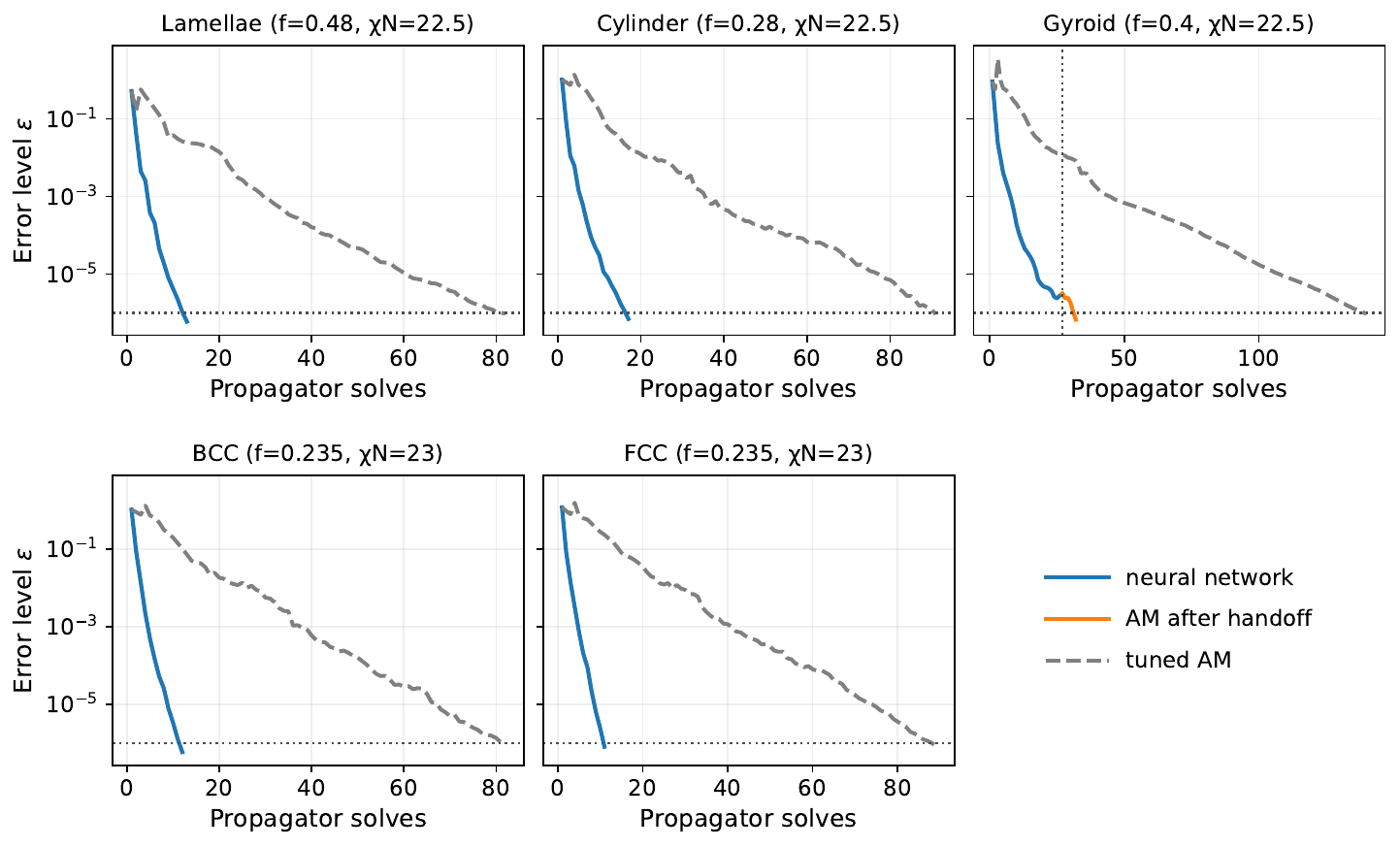}
\caption{Representative fixed-box convergence histories for the hybrid iteration and tuned AM. Orange segments indicate AM updates after handoff; dotted lines mark the convergence tolerance and handoff.}
\label{fig:fixed-box-convergence}
\end{figure}

We next evaluate the final networks using the hybrid iteration described in Sec.~\ref{validation-and-matched-benchmarks}, in which the error contraction criterion determines when to hand off field updates to AM. In the fixed-box benchmark starting from GRF-perturbed reference fields, all runs converge, with per-morphology median wall-time speedups of 4.4–6.1× over tuned AM (Table~\ref{tab:fixed-box-performance}). Figure~\ref{fig:validation-speedups} shows the per-system speedups, and Fig.~\ref{fig:fixed-box-convergence} shows representative convergence traces. The handoff occurs in 28 of the 279 starts.

The speedup depends on the initial field configuration. To model parameter scans that use neighboring converged solutions, we also evaluate each validation system starting from the converged fields of its three nearest training systems of the same morphology. From these initial fields, all runs still converge but the hybrid speedup decreases to 1.3–3.2× because tuned AM itself requires fewer propagator solves.

We then consider calculations starting from the ordered seed field of each morphology. The hybrid achieves speedups of 1.5× for lamellae, 2.5× for cylinders, and 1.9× for the gyroid. For BCC and FCC, every run requires a handoff to AM, and the median wall-time speedup is 1.0× for both. In most BCC runs, AM takes over early and restarts from the initial seed. For FCC, the network often partially relaxes the field before the handoff, reducing the number of propagator solves but providing little net wall-time benefit. These results show that the acceleration depends on the initial field configuration, with the largest speedups obtained from GRF-perturbed reference fields.

Additional checks of the free energy, incompressibility, and density differences confirm the numerical accuracy of the converged solutions, as reported in Sec.~S3 of the Supplemental Material.

\begin{table}[htbp]
\caption{Fixed-box performance of the hybrid iteration compared with tuned AM}
\label{tab:fixed-box-performance}
\centering
\small
\setlength{\tabcolsep}{5pt}
\renewcommand{\arraystretch}{1.14}
\begin{adjustbox}{max width=\linewidth}
\begin{tabular}{lrrrrrr}
\toprule
Morphology & \makecell{AM time\\(s)} & \makecell{Hybrid time\\(s)} & \makecell{Hybrid\\solves} & \makecell{Solve\\reduction} & \makecell{Wall-time\\speedup} & Range \\
\midrule
Lamellae & 6.8 & 1.5 & 13 & 5.3× & 4.4× & 2.9--5.6 \\
Cylinder & 9.9 & 2.0 & 15 & 5.5× & 4.9× & 4.1--5.3 \\
Gyroid & 11.2 & 1.7 & 16 & 7.3× & 5.7× & 5.4--7.1 \\
BCC & 7.7 & 1.5 & 12 & 6.5× & 5.5× & 4.5--6.5 \\
FCC & 8.6 & 1.6 & 12 & 7.5× & 6.1× & 4.7--7.8 \\
\bottomrule
\end{tabular}
\end{adjustbox}
\end{table}

\subsection{Variable-cell performance}\label{variable-cell-performance}

\begin{figure}[htbp]
\centering
\includegraphics[width=1.000\linewidth]{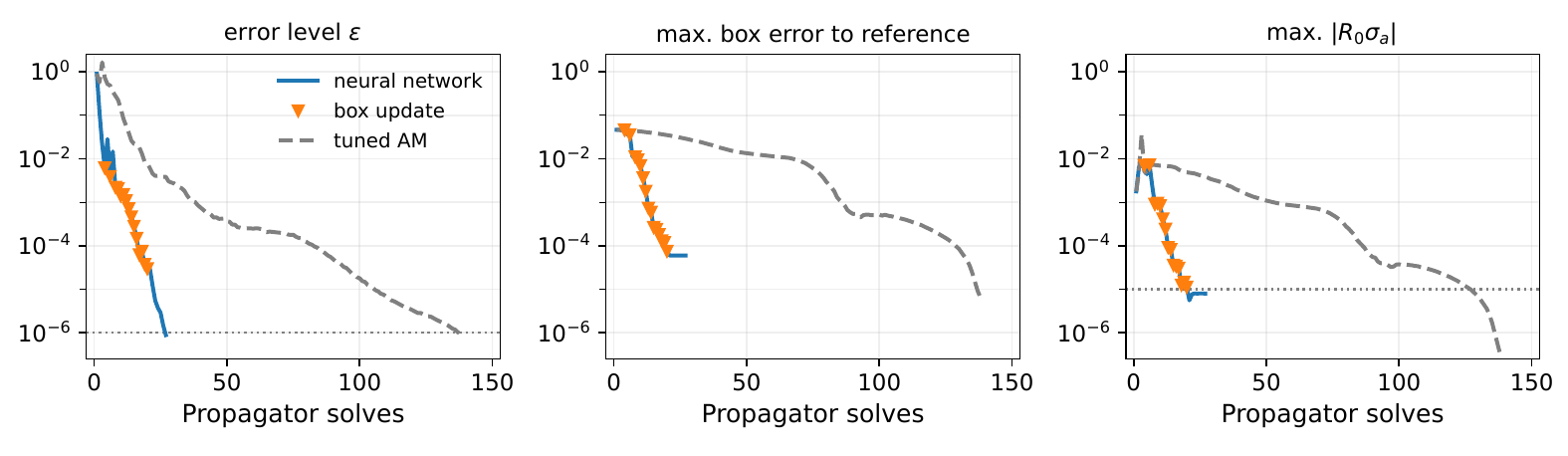}
\caption{Representative variable-cell convergence histories for the hybrid iteration and tuned AM in a gyroid system at \((f,\chi N)=(0.36,19.5)\). The panels show the field error, maximum deviation of the box lengths from the reference, and maximum stress magnitude. Triangles mark box updates during the neural stage; dotted lines indicate the field and stress tolerances.}
\label{fig:variable-cell-convergence}
\end{figure}

We next evaluate the hybrid iteration in variable-cell calculations, allowing the box lengths to relax along with the fields.
All benchmark runs with GRF starts for the 23 systems satisfy both the field and stress convergence criteria. The hybrid achieves per-morphology median wall-time speedups of 2.7--4.5\(\times\) over tuned AM, with an overall median of 3.2\(\times\) (Table~\ref{tab:variable-cell-performance}). Figure~\ref{fig:variable-cell-convergence} illustrates the relaxation of the fields, box lengths, and stress.

Speedups are smaller in variable-cell calculations than in fixed boxes because each box update changes the field saddle-point problem, requiring additional field updates during relaxation. At the same time, the wall-time speedups are closer to the corresponding reductions in propagator solves than in fixed-box calculations, because stress evaluation increases the cost of each solve relative to neural inference.

As described in Sec.~\ref{self-consistent-field-theory-and-updates}, the neural stage uses an explicit stress step for box relaxation, whereas variable-cell AM incorporates the box lengths into its Anderson-mixed vector. To assess the effect of this difference, we compare conventional variable-cell AM with an AM variant that updates the box lengths using the explicit stress step. Both variants are tuned independently and evaluated from identical initial conditions. The median wall-time ratios of conventional AM to this variant are 1.0, 1.0, 1.2, and 1.0 for lamellae, cylinders, the gyroid, and BCC, respectively. These results suggest that the learned field updates, rather than the different box update rule alone, account for most of the hybrid acceleration.

\begin{table}[htbp]
\caption{Matched variable-cell benchmark for 23 systems. Both methods must satisfy \(\epsilon<10^{-6}\) and \(\max_a|R_0\sigma_{a}|<10^{-5}\); all runs do so. Each solve supplies both the residual and the stress. Counts, paired reductions, speedups, and per-system ranges are aggregated as in Table~\ref{tab:fixed-box-performance}. Box update counts include updates during the AM tail.}
\label{tab:variable-cell-performance}
\centering
\small
\setlength{\tabcolsep}{5pt}
\renewcommand{\arraystretch}{1.14}
\begin{adjustbox}{max width=\linewidth}
\begin{tabular}{lrrrrrr}
\toprule
Morphology & \makecell{AM\\solves} & \makecell{Hybrid\\solves} & \makecell{Hybrid box\\updates} & \makecell{Solve\\reduction} & \makecell{Wall-time\\speedup} & Range \\
\midrule
Lamellae & 63 & 20 & 15 & 3.0× & 2.7× & 2.4--2.9 \\
Cylinder & 91 & 22 & 13 & 3.9× & 3.8× & 3.2--4.2 \\
Gyroid & 138 & 30 & 16 & 4.7× & 4.5× & 3.7--5.2 \\
BCC & 97.5 & 29.5 & 19 & 3.2× & 3.0× & 2.5--3.3 \\
\bottomrule
\end{tabular}
\end{adjustbox}
\end{table}

\subsection{Robustness across grid resolutions}\label{robustness-across-grid-resolutions}

Practical SCFT calculations use different spatial grid resolutions to balance numerical accuracy and computational cost. In this respect, the FNO is well suited to accelerating SCFT iterations, since its learned weights act on Fourier modes indexed by integer wavevectors rather than individual grid points, allowing the same network to be evaluated at different resolutions. We test this by repeating the fixed-box benchmark at \(32^3\) and \(96^3\), in addition to the training resolution \(64^3\), while keeping the physical box lengths unchanged. The reference fields are resampled spectrally, new GRF perturbations are generated at each resolution, and the AM parameters are retuned.

At \(96^3\), all runs converge, with per-morphology median wall-time speedups of 4.4--5.3\(\times\), compared with 4.4--6.1\(\times\) at \(64^3\) (Table~\ref{tab:grid-transfer}). Hybrid solve counts remain nearly unchanged, although handoffs increase from 28 to 44 of the 279 start–network pairs, mainly for the sphere morphologies. FCC shows the largest decrease in speedup, from 6.1\(\times\) to 5.2\(\times\).
At \(32^3\), all runs also converge, but the speedups decrease to 2.0--3.5\(\times\). Handoffs become much more frequent for cylinders (43/45 pairs) and the gyroid (41/45 pairs), increasing the number of AM updates after handoff. In addition, the smaller number of grid points at \(32^3\) reduces the cost of propagator solves more than that of network evaluation, further limiting the wall-time speedup.

\begin{table}[htbp]
\caption{Fixed-box hybrid performance across grid resolutions}
\label{tab:grid-transfer}
\centering
\small
\setlength{\tabcolsep}{5pt}
\renewcommand{\arraystretch}{1.14}
\begin{adjustbox}{max width=\linewidth}
\begin{tabular}{llrrrr}
\toprule
Grid & Morphology & \makecell{AM\\solves} & \makecell{Hybrid\\solves} & \makecell{Solve\\reduction} & \makecell{Wall-time\\speedup} \\
\midrule
\(32^3\) & Lamellae & 64 & 14 & 4.6× & 3.0× \\
 & Cylinder & 183 & 81 & 2.1× & 2.0× \\
 & Gyroid & 181 & 67 & 2.7× & 2.3× \\
 & BCC & 76.5 & 13 & 5.3× & 3.5× \\
 & FCC & 87 & 23 & 3.8× & 2.5× \\
\midrule
\(64^3\) & Lamellae & 66 & 13 & 5.3× & 4.4× \\
 & Cylinder & 90 & 15 & 5.5× & 4.9× \\
 & Gyroid & 121 & 16 & 7.3× & 5.7× \\
 & BCC & 78.5 & 12 & 6.5× & 5.5× \\
 & FCC & 91 & 12 & 7.5× & 6.1× \\
\midrule
\(96^3\) & Lamellae & 68 & 13 & 5.2× & 4.4× \\
 & Cylinder & 91 & 15 & 5.4× & 4.6× \\
 & Gyroid & 117 & 16 & 6.3× & 5.3× \\
 & BCC & 79 & 12.5 & 6.1× & 5.1× \\
 & FCC & 92 & 13.5 & 6.0× & 5.2× \\
\bottomrule
\end{tabular}
\end{adjustbox}
\end{table}

\FloatBarrier
\section{Discussions}\label{discussions}

The contrast between offline-only and on-policy training highlights an important distinction between learning field corrections and learning an effective iterative update rule. Additional optimization on stored samples alone does not ensure convergence when the network is applied repeatedly. On-policy rollouts address this difficulty by incorporating the states encountered during the network's own iterations into training.

Gauge fixing provides another important contribution by reducing the ambiguity associated with rigid translations of the ordered structures, thereby avoiding the need for the network to correct small, physically unnecessary translations. We performed a gauge-fixing ablation by training an additional network without the translation-mode projection, using the same training protocol and random seed as one of the three final networks. Without gauge fixing, network-alone convergence decreases from 93/93 to 49/93 runs, while fixed-box AM handoffs increase from 10/93 to 79/93. Hybrid speedups also decrease across all five morphologies (Sec.~S5 of the Supplemental Material).

The practical benefit of the hybrid iteration depends on how an SCFT calculation is initialized. GRF-perturbed reference fields provide a controlled benchmark, but actual calculations may start from neighboring converged solutions during parameter scans or from ordered seeds when no nearby solution is available. The smaller speedups observed for these starts indicate that the gains measured in the GRF-start benchmark are not necessarily representative of every application.

The AM fallback improves robustness when neural updates become ineffective, but does not guarantee convergence from arbitrary initial conditions. For example, in variable-cell BCC calculations starting from ordered seeds, 3/24 hybrid runs fail to converge even after the handoff to AM (Sec. S4 of the Supplemental Material).
The results across grid resolutions demonstrate robustness to changes in spatial discretization, but not necessarily to changes in physical system size. In particular, transfer to larger boxes containing multiple structural periods remains untested.
Generalization to untrained morphologies is also limited: in a fixed-box test on the Fddd morphology, which was absent from the training set, none of the nine hybrid runs reduces the number of propagator solves relative to tuned AM (Sec. S4 of the Supplemental Material).
More generally, the present model is restricted to linear AB diblock melts and orthorhombic cells without shear.

Possible extensions include training on larger simulation boxes, additional morphologies, and a wider region of the \((f,\chi N)\) plane.
Incorporating ordered seeds into rollouts may improve performance when no nearby converged solution is available.
Applying the method to other chain architectures or learning box-length updates together with field corrections could be another extension.

The computational benefit must also be weighed against the cost of training. Training each network requires about 43 GPU hours, while generating the shared reference and training data requires about 12 GPU hours. With typical fixed-box savings of roughly 5–10 s per calculation, a rough comparison of GPU time suggests a break-even point about \(3\times10^4\) calculations for one network, although training and benchmarks used different GPUs. Thus, the approach is most attractive when a trained network can be reused across many SCFT calculations, rather than trained for an isolated problem. We plan to release the trained final networks, together with the associated SCFT code, in a public GitHub repository. This would allow other researchers to use the pretrained models without repeating the training process, making the method more practical even for studies involving relatively few SCFT calculations.

\section{Conclusions}\label{conclusions}

We have developed a neural-assisted SCFT iteration using a single FNO trained on 93 AB diblock copolymer systems of five ordered morphologies, spanning broad ranges of \(0.18\leq f \leq 0.50\) and \(12\leq \chi N \leq 26\). In the validation systems, the hybrid iteration achieves median wall-time speedups of 4.4--6.1\(\times\) in fixed boxes and 2.7--4.5\(\times\) in variable cells relative to tuned AM. These gains are obtained while the network supplies only field updates: numerical propagator solves still evaluate the SCFT residual, an explicit stress step updates the box during the neural stage, and the same convergence criteria apply to AM and the hybrid.

Within this scope, combining learned field updates with a numerical AM handoff reduces the number of expensive propagator solves while retaining the established SCFT residual evaluation and convergence criteria. More broadly, these results suggest that  the training distribution and the treatment of symmetry in correction targets matter for the convergence behavior of an iterated neural operator.

\section*{Supplemental Material}\label{supplemental-material}

The Supplemental Material contains the reference solution and gauge projection details (Sec.~S1), the octahedral Fourier parameterization (Sec.~S2), reproducibility information and per-system diagnostics (Sec.~S3), additional benchmark protocols and initial state tests (Sec.~S4), training data and gauge-fixing comparisons (Sec.~S5), and training implementation details (Sec.~S6) \cite{SupplementalMaterial}.

\section*{Data and code availability}\label{data-and-code-availability}

The resources designated for release are the trained networks, the network definition, the reference solutions for the validation systems, and a demonstration script comparing one neural-assisted relaxation with AM. These resources will be made publicly available in a GitHub repository.

\section*{Acknowledgments}\label{acknowledgments}

This research was supported by Basic Science Research Program through the National Research Foundation of Korea (NRF) funded by the Ministry of Education(RS-2025-25425339) and by the National Research Foundation of Korea (NRF) grant funded by the Korea government (MSIT) (NRF-2022R1C1C2010613 and RS-2024-00348534). We thank the Center for Advanced Computation at Korea Institute for Advanced Study for providing computing resources.

\section*{Competing interests}\label{competing-interests}

The authors declare no competing financial interest.

\FloatBarrier
\nocite{21Beardsley_Matsen_JCP,82Rajaraman_NorthHolland,16Cohen_Welling_ICML}
\begingroup
\small
\bibliographystyle{unsrt}
\bibliography{references}
\endgroup
\end{document}


\thispagestyle{plain}
\begin{center}
{\Large\bfseries Supplemental Material\par}
\vspace{8pt}
{\large\bfseries Accelerating polymer self-consistent field theory iteration with a Fourier neural operator\par}
\vspace{10pt}
Yongjin Lee$^{1}$, Jaeup U. Kim$^{1,*}$, and Daeseong Yong$^{2,*}$\par
\vspace{6pt}
{\small $^{1}$Department of Physics, Ulsan National Institute of Science and Technology (UNIST), Ulsan 44919, Republic of Korea\par}
{\small $^{2}$Center for AI and Natural Sciences, Korea Institute for Advanced Study (KIAS), Seoul 02455, Republic of Korea\par}
\vspace{4pt}
{\small $^{*}$Corresponding authors: jukim@unist.ac.kr; yongdd@kias.re.kr\par}
\end{center}

This document supplements the main text, whose notation it uses. Section~\ref{app:data} gives the details of data generation and gauge
fixing. Section~\ref{app:orbit} describes the octahedral spectral parameterization. Section~\ref{app:repro}
contains the reproducibility notes with physical diagnostics, the per-system fixed-box and variable-cell results,
the variable-cell Anderson mixing (AM) control, and the training variability. Section~\ref{app:details} gives
further benchmark details that the main text summarizes: the validation coordinates and starts; AM tuning, timing,
and aggregation; the stopping and handoff rules, with representative splits of runs into neural and AM-tail updates;
the neighbor starts; the variable-cell update parameters; a variable-cell trial on the FCC systems; the analysis of
other grid resolutions; the ordered-seed starts; and the test on the untrained Fddd morphology.
Section~\ref{app:datavariants} compares networks trained on only one of two groups of offline samples (perturbed
saddle points; the solutions of other entries) with the networks of the main text, and also reports a network
trained without the gauge fixing. Section~\ref{app:trainingdetails} gives training details: the optimizer step of
the combined stage and the storage precision of the offline samples.

\tableofcontents
\clearpage
\section{Equilibrium Solutions and Gauge Fixing}\label{app:data}
The training systems comprise 20 lamellar, 13 cylinder, 18 gyroid, 21 BCC, and 21 FCC systems;
the BCC and FCC training coordinates coincide.

\begin{figure}[htbp]\centering
\includegraphics[width=\linewidth]{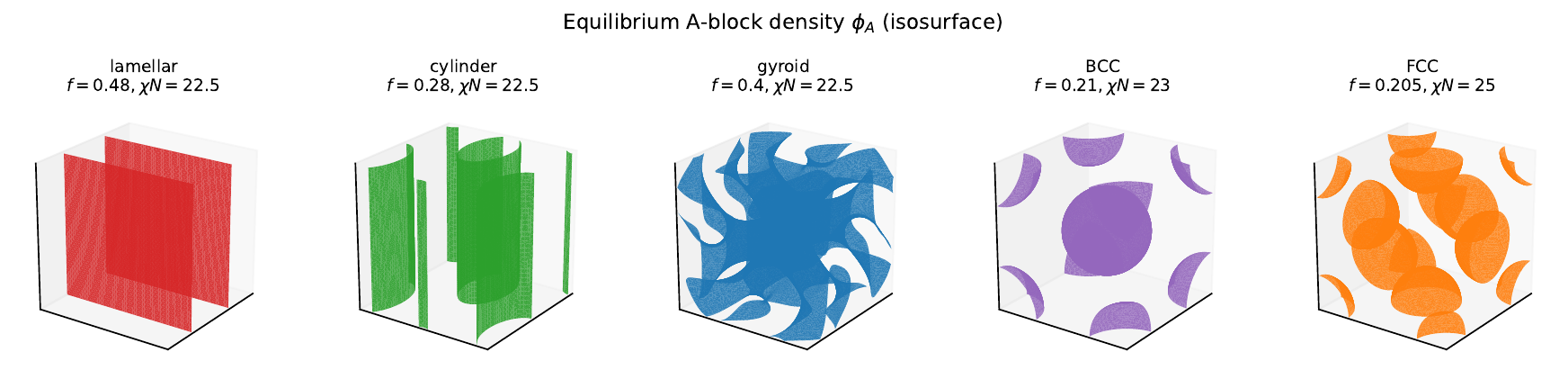}
\caption{Equilibrium A-block density $\phi_A$ (isosurface) for one representative of each of
the five morphologies covered by the single network of the main text: lamellar, cylinder,
gyroid, and BCC and FCC spheres.}
\label{fig:gallery}
\end{figure}
This section derives the gauge-fixing projection used for the regression target of the main text. The projection is applied to training targets, not to the predicted update;
inference does not require the stored reference saddle point.
On a periodic grid, $\weq(\mathbf{r}-\delta_a \mathbf{e}_a)\simeq\weq(\mathbf{r})-\delta_a\partial_a\weq(\mathbf{r})$
for a small displacement $\delta_a$ along axis $a$, where $\mathbf{e}_a$ is the unit vector along that axis. The three gradient fields $g^{(a)}=\partial_a\weq$ span
the tangent space of the translation manifold. They are the translation zero modes of the
symmetry-broken saddle \cite{82Rajaraman_NorthHolland}. We compute them by spectral differentiation, which
multiplies each Fourier coefficient by $2\pi\mathrm{i}k_a/n_a$ before transforming back,
where $k_a$ is the signed integer Fourier index and $n_a$ is the number of grid points along
axis $a$. This gives the derivative of the band-limited periodic field in grid-index coordinates. 

The rigid shift subtracted in the gauge fixing is obtained as follows. Using the inner product
$(u,v)=\sum_K\sum_{\mathbf{r}} u_K(\mathbf{r})v_K(\mathbf{r})$ summed over grid points and both components, we determine the shift $\boldsymbol{\delta}=(\delta_x,\delta_y,\delta_z)$ that minimizes the squared
fitting error $\big\lVert(\weq-w)-\sum_a \delta_a\,g^{(a)}\big\rVert^2$. The minimizer gives the best
least-squares representation of the raw correction as a combination of the three translation modes. Setting
the derivative of the squared fitting error with respect to each $\delta_a$ to zero gives
\begin{equation}
  \Big(g^{(a)},\,(\weq-w)-\sum_{a'}\delta_{a'}\,g^{(a')}\Big)=0,
  \label{eq:fit-orthogonality}
\end{equation}
that is, the remaining fitting error must be orthogonal to every mode $g^{(a)}$. Expanding the inner
product and collecting the known term on the right-hand side converts these three conditions
into the $3\times3$ linear system
\begin{equation}
  \sum_{a'} (g^{(a)},g^{(a')})\,\delta_{a'}=(g^{(a)},\,\weq-w).
  \label{eq:gauge-gram}
\end{equation}
The right-hand side measures how much the raw correction overlaps each translation mode. The
coefficient matrix $G_{aa'}=(g^{(a)},g^{(a')})$ is the overlap (Gram) matrix of the modes
themselves, and its off-diagonal entries are in general nonzero because the modes need not be mutually orthogonal.
After the projection, the spatial mean of each component of the target is subtracted, as in
the main text.

For lamellae the Gram matrix has rank at most one, and for cylinders it has rank at most two, so $G$ has
null directions. A small diagonal regularizer ($10^{-12}$ times the identity, negligible against the nonzero entries of $G$) is always
added to $G$, which makes the system solvable in these cases. Both the gradients and the
regularizer are expressed in grid-index coordinates, so the projection is the same operation in
the equilibrium box and in a strained box.
The projection is a tangent-space correction at the stored saddle point of the entry, not an exact alignment for
arbitrary finite translations. A shift of a reference field by a whole number of grid spacings leaves its error level
unchanged, whereas a shift by half a spacing, applied by Fourier interpolation, leaves it below $10^{-8}$ for the lamellar
and BCC references we tested but raises it to $4\times10^{-7}$ for a cylinder reference and to about $10^{-5}$ for a
gyroid reference, whose grid spacing is the coarsest in the set. For Type~2 and Type~3 samples, which place the saddle point of one entry in the box of a second entry and use
the saddle point of the second entry as the target, the projection therefore requires that the saddle points of one morphology share their position
on the grid. We checked the cross-correlation of the equilibrium reference fields of 60 random pairs
of training systems of the same morphology. It peaks at zero shift in 59 pairs. In the remaining
gyroid pair it peaks at a shift of half the cell along all three axes, the body-centering translation
of the gyroid's space group, which maps the structure onto itself (the correlation at that shift
equals the zero-shift value). Therefore, in every checked pair, the two fields are not shifted relative to each other.
\FloatBarrier
\section{Octahedral Spectral Parameterization}\label{app:orbit}
The field-update operator has a discrete symmetry of the cubic computational grid on which
the fields are sampled ($64$ points along each of the three axes). Relabeling the grid axes, by permuting them or reflecting them through the box center, maps any state to an equally valid state, and the correct update transforms in the same way. These relabelings form the
\emph{octahedral point group}, the symmetry group of a cube: the $48$ operations built from the
$6$ orderings of the three axes and the $8$ choices of sign (reflection) on them. Formally, a
relabeling $g$ acts on a scalar field by moving its values, $(T_g w)(\mathbf{r})=w(g^{-1}\mathbf{r})$,
and the update map $\mathcal{N}$ is \emph{equivariant} when
\begin{equation}
  \mathcal{N}(T_g w)=T_g\,\mathcal{N}(w)\qquad\text{for every $g$ in the group}.
  \label{eq:equivdef}
\end{equation}
A network built with this symmetry returns consistent predictions on all $48$ relabelings of a
state, and it does not have to learn this symmetry from data.

Two points should be noted. First, this is equivariance of the \emph{map}, not symmetry of a single state. Second,
it does not require a cubic box. The simulation cells are in general orthorhombic
($L_x\neq L_y\neq L_z$), a shape with no octahedral symmetry. The operator nevertheless commutes with
a relabeling, because the edge lengths $(L_x,L_y,L_z)$ transform \emph{together with} the
field. A permutation of the grid axes permutes the fields and the box vector in the same way.

The group acts on the spatial grid, not on the feature channels, and the fields are scalars.
Consequently, the layers that act point by point, or through spatial statistics that a
relabeling leaves unchanged, commute with any axis relabeling without any modification. These are the
pointwise linear layers, the nonlinearity, the per-channel instance
normalization, and the feature-wise modulation. The feature-wise modulation is spatially uniform, so it commutes with a relabeling provided that
its conditioning does not depend on how the axes are labeled. We therefore condition on
permutation-invariant summaries of the box, namely the arithmetic, quadratic, and geometric means of
the three box lengths. The only layer that does not commute is
the spectral convolution, because its learned weights are indexed by the Fourier wavevector
$\mathbf{k}$, and relabeling the axes permutes the components of $\mathbf{k}$ and reverses their signs. Making
the whole network equivariant therefore requires a constraint on this single layer only. This approach is the Fourier-domain form of the
group-equivariant convolution framework of Cohen and Welling \cite{16Cohen_Welling_ICML}.

\begin{figure}[htbp]\centering
\includegraphics[width=\linewidth]{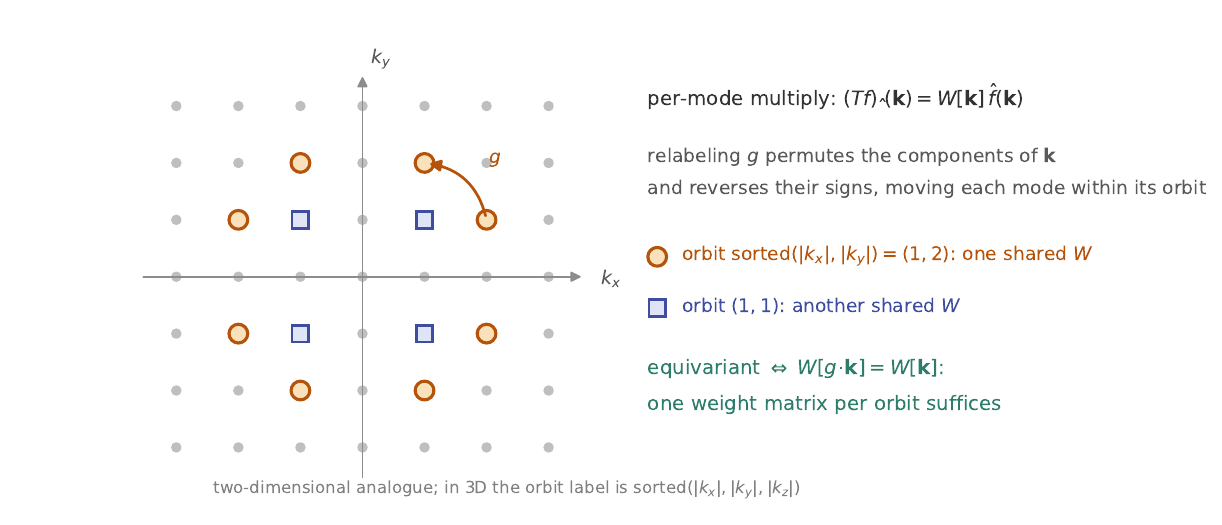}
\caption{Octahedral weight tying of the spectral layer, shown for the two-dimensional
analogue. The layer multiplies each Fourier mode by a learned weight. An axis relabeling
permutes the components of $\mathbf{k}$ and reverses their signs, moving each mode within its \emph{orbit}.
The layer is equivariant if and only if all modes of an orbit share one weight, and this is the only constraint that the construction imposes.}
\label{fig:equiv}
\end{figure}

In the spectral layer of the main-text network, each retained mode is multiplied
by a learned weight matrix $W[\mathbf{k}]$. Consider first a layer whose weights do not depend
on the box. A relabeling moves the Fourier
coefficients with the modes, so Eq.~(\ref{eq:equivdef}) applied to this layer requires
\begin{equation}
  W[g\mathbf{k}]=W[\mathbf{k}]\qquad\text{for every $g$}:
  \label{eq:orbittie}
\end{equation}
the weight must be constant over each \emph{orbit} of the group, the set of wavevectors related to one
another by permuting the components of $\mathbf{k}$ and reversing their signs (Fig.~\ref{fig:equiv}). An orbit is uniquely labeled by the sorted
triple of absolute components $(|k_x|,|k_y|,|k_z|)$, so we assign one weight matrix per orbit
and share it across the orbit's modes. The inversion
$\mathbf{k}\!\to\!-\mathbf{k}$ belongs to the group, and the fields are real, so the
coefficients at $\mathbf{k}$ and $-\mathbf{k}$ are complex conjugates. For this scalar, translation-invariant spectral layer, each orbit weight must therefore
be \emph{real}, which makes the layer a zero-phase, parity-symmetric filter.
Tying the weights in this way does not change the computational cost of an ordinary spectral
convolution (one forward transform, one multiplication per mode, one inverse transform). It reduces
the number of independent spectral parameters from one matrix per retained mode to one matrix per orbit, a fortyfold
reduction.

The network of the main text multiplies the orbit matrix by a gate factor that depends on the
physical wavevector of the mode:
\begin{equation}
  W[\mathbf{k};\mathbf L]=A_{\mathrm{orbit}(\mathbf{k})}\,
  \operatorname{diag}\!\big(\gamma(|\boldsymbol{\kappa}|^2)\big),
  \qquad \kappa_a=\frac{2\pi k_a}{L_a}.
  \label{eq:physical-gate}
\end{equation}
Here $W[\mathbf{k};\mathbf L]$ is the matrix applied to mode $\mathbf{k}$ at box lengths
$\mathbf L$, $A_{\mathrm{orbit}(\mathbf{k})}$ is the shared orbit matrix, and
$\boldsymbol{\kappa}$ is the physical wavevector in units of $1/R_0$. The gate $\gamma$ is a
two-layer network with one input, $32$ hidden units, and one output per channel. Its input is
$\ln(1+|\boldsymbol{\kappa}|^2)$ rescaled to order one by a fixed shift and scale, and its output is added to
the constant $1$. Its last layer is initialized to zero, so training starts from the orbit-tied layer and
learns the wavevector dependence as a correction. One such network is shared by all modes of a
spectral layer. The gate output is real, so the gated weight stays real. When the box is relabeled together with the fields, as above, the
condition of Eq.~(\ref{eq:equivdef}) becomes $W[g\mathbf{k};g\mathbf L]=W[\mathbf{k};\mathbf L]$ for every
$g$. Here $g\mathbf L$ denotes the permutation of the box lengths; reflections leave their positive values unchanged. It holds because a relabeling permutes the components of $\mathbf{k}$ and of
$\mathbf L$ in the same way and reverses the signs of some components of $\mathbf{k}$, which leaves both the orbit and $|\boldsymbol{\kappa}|^2=\sum_a(2\pi k_a/L_a)^2$
unchanged. Unlike
symmetric summaries of the lengths alone, $|\boldsymbol{\kappa}|^2$ couples each wavevector component to
the length of its own axis, so the gate distinguishes a box strained along $x$ from one
strained along $y$: for $L_x\neq L_y$ the modes $(1,0,0)$ and $(0,1,0)$ receive different gate factors.
The conditioning vector, by contrast, contains the three length means, which are symmetric in the
axes and pass the size and anisotropy of the box to the modulation layers without breaking
the symmetry. The gate factors depend only on the box lengths and are evaluated at negligible cost in every forward pass, so a
box update in variable-cell calculations needs no additional work.

Every conditioning entry is brought to order one by a fixed linear rescaling (a
constant scale and, for the logarithms, a constant shift). These fixed transformations
retain the scale information supplied by the logarithms of the input standard deviations.

The parameter count follows from the orbit count. With $M=16$ there are $816$ orbits
($=\binom{18}{3}$, the sorted triples of absolute components below $16$), and one real
$64\times64$ matrix per orbit gives $3{,}342{,}336$ weights per layer and $13{,}369{,}344$ in
the four layers. The four gate networks add $8{,}704$, and with the pointwise layers, the
modulation, and the heads the network has $13{,}435{,}524$ parameters. The untied operator at
the same width and bandwidth, the standard Fourier neural operator (FNO) with $16$ modes per axis,
has one complex matrix for each of its $32\times32\times16$ retained modes of the half
spectrum, that is, $536{,}870{,}912$ real weights in the four layers. This is the fortyfold reduction
stated in the main text.
\FloatBarrier
\section{Reproducibility, Physical Diagnostics, and Training Variability}\label{app:repro}
The three trained networks, the network definition, the reference solutions of the 31 validation
systems, and a script that runs one relaxation with the network and with AM from a perturbed start
will be made available in a public GitHub repository.
All 1944{} measured runs in the matched GRF-start benchmarks satisfy the corresponding stopping conditions.
These comprise $31\times3\times4\times3=1{,}116$ fixed-box runs and
$23\times3\times4\times3=828$ variable-cell runs: three starts per system,
AM and one hybrid run for each of the three trained networks, and three timing repeats.
Before timing repeats, there are 279 fixed-box and 207 variable-cell start--network
pairs, or 486{} paired comparisons in total.

Table~\ref{tab:fixedsys} lists the per-system results of the fixed-box benchmark, and
Table~\ref{tab:trainingvariance} lists the per-morphology median wall-time speedups separately for
each trained network and start. Table~\ref{tab:accuracy} gives the final physical diagnostics,
Table~\ref{tab:varcellsys} gives the per-system variable-cell results, and Table~\ref{tab:amcontrol} gives the
variable-cell control in which AM moves the box by the explicit stress step.

\begin{table}[htbp]\centering
\caption{Per-system fixed-box results from which Table~2 of the main text is computed: the paired
quantities of Eq.~(\ref{eq:aggregation}), aggregated by medians over three
timing repeats, three starts, and three trained networks.}
\label{tab:fixedsys}
\begin{tabular}{llcccc}
\toprule
system $(f,\chi N)$ & morphology & AM solves & hybrid solves & solve reduction & wall-time speedup\\
\midrule
$(0.400,13.5)$ & lamellar & 44 & 13 & $3.38\times$ & $2.86\times$\\
$(0.400,22.5)$ & lamellar & 76 & 13 & $5.69\times$ & $4.93\times$\\
$(0.440,19.5)$ & lamellar & 66 & 13 & $5.31\times$ & $4.44\times$\\
$(0.480,13.5)$ & lamellar & 41 & 11 & $3.64\times$ & $2.89\times$\\
$(0.480,22.5)$ & lamellar & 82 & 13 & $6.31\times$ & $5.61\times$\\
$(0.240,22.5)$ & cylinder & 90 & 15 & $5.93\times$ & $4.95\times$\\
$(0.280,19.5)$ & cylinder & 76 & 14 & $5.43\times$ & $4.49\times$\\
$(0.280,22.5)$ & cylinder & 91 & 15 & $6.07\times$ & $5.30\times$\\
$(0.320,19.5)$ & cylinder & 78 & 15 & $5.33\times$ & $4.10\times$\\
$(0.320,22.5)$ & cylinder & 93 & 17 & $5.53\times$ & $4.95\times$\\
$(0.320,16.5)$ & gyroid & 100 & 16 & $6.25\times$ & $5.37\times$\\
$(0.320,22.5)$ & gyroid & 141 & 17 & $8.18\times$ & $7.10\times$\\
$(0.360,19.5)$ & gyroid & 121 & 15 & $8.00\times$ & $6.65\times$\\
$(0.400,16.5)$ & gyroid & 96 & 15 & $6.40\times$ & $5.62\times$\\
$(0.400,22.5)$ & gyroid & 139 & 19 & $7.32\times$ & $5.71\times$\\
$(0.190,25)$ & BCC & 72 & 12 & $5.92\times$ & $4.94\times$\\
$(0.205,25)$ & BCC & 79 & 12 & $6.58\times$ & $5.43\times$\\
$(0.210,23)$ & BCC & 66 & 12 & $5.50\times$ & $4.49\times$\\
$(0.210,25)$ & BCC & 80 & 12 & $6.67\times$ & $5.59\times$\\
$(0.235,23)$ & BCC & 81 & 12 & $6.83\times$ & $5.84\times$\\
$(0.265,19)$ & BCC & 70 & 12 & $5.83\times$ & $4.65\times$\\
$(0.265,21)$ & BCC & 78 & 12 & $6.50\times$ & $5.52\times$\\
$(0.265,25)$ & BCC & 113 & 14 & $8.07\times$ & $6.47\times$\\
$(0.190,25)$ & FCC & 83 & 15 & $5.53\times$ & $4.69\times$\\
$(0.205,25)$ & FCC & 94 & 12 & $7.92\times$ & $6.69\times$\\
$(0.210,23)$ & FCC & 92 & 12 & $7.67\times$ & $6.21\times$\\
$(0.210,25)$ & FCC & 96 & 12 & $8.00\times$ & $7.15\times$\\
$(0.235,23)$ & FCC & 89 & 12 & $7.42\times$ & $6.06\times$\\
$(0.265,19)$ & FCC & 71 & 12 & $6.08\times$ & $5.41\times$\\
$(0.265,21)$ & FCC & 90 & 12 & $7.25\times$ & $5.99\times$\\
$(0.265,25)$ & FCC & 133 & 14 & $9.14\times$ & $7.84\times$\\
\bottomrule
\end{tabular}
\end{table}

\begin{table}[htbp]\centering
\caption{Median matched wall-time speedup across each morphology's validation systems,
reported separately for every trained network and start. The first five groups use the
fixed box, and the remaining groups use the variable-cell benchmark with the $\pm5\%$ box
perturbation. Each iteration time is the median of three timing repeats, and each speedup pairs two runs from the same start on the same
GPU. The table shows the dependence on the start, which would not be visible in an aggregate
over starts.}
\label{tab:trainingvariance}
\begin{tabular}{lcccc}
\toprule
cell / morphology & start & network 1 & network 2 & network 3\\
\midrule
lamellar & 1 & $4.23\times$ & $4.44\times$ & $4.48\times$\\
 & 2 & $4.97\times$ & $4.31\times$ & $4.40\times$\\
 & 3 & $4.74\times$ & $4.43\times$ & $3.95\times$\\
cylinder & 1 & $4.99\times$ & $4.92\times$ & $4.62\times$\\
 & 2 & $4.95\times$ & $4.21\times$ & $4.58\times$\\
 & 3 & $4.49\times$ & $4.44\times$ & $4.77\times$\\
gyroid & 1 & $6.53\times$ & $6.51\times$ & $6.36\times$\\
 & 2 & $2.35\times$ & $6.39\times$ & $5.96\times$\\
 & 3 & $5.71\times$ & $6.09\times$ & $6.39\times$\\
BCC & 1 & $5.37\times$ & $4.48\times$ & $5.13\times$\\
 & 2 & $5.54\times$ & $5.12\times$ & $5.02\times$\\
 & 3 & $5.46\times$ & $5.24\times$ & $5.69\times$\\
FCC & 1 & $6.34\times$ & $6.88\times$ & $6.17\times$\\
 & 2 & $6.54\times$ & $4.86\times$ & $5.59\times$\\
 & 3 & $5.42\times$ & $6.55\times$ & $5.37\times$\\
variable lamellar & 1 & $2.94\times$ & $2.99\times$ & $2.74\times$\\
 & 2 & $2.70\times$ & $3.02\times$ & $2.72\times$\\
 & 3 & $2.64\times$ & $2.76\times$ & $2.64\times$\\
variable cylinder & 1 & $3.40\times$ & $3.78\times$ & $3.77\times$\\
 & 2 & $3.04\times$ & $3.61\times$ & $3.72\times$\\
 & 3 & $3.70\times$ & $3.62\times$ & $3.93\times$\\
variable gyroid & 1 & $4.15\times$ & $4.44\times$ & $4.28\times$\\
 & 2 & $4.60\times$ & $5.16\times$ & $4.44\times$\\
 & 3 & $4.89\times$ & $4.96\times$ & $5.02\times$\\
variable BCC & 1 & $2.57\times$ & $2.70\times$ & $3.03\times$\\
 & 2 & $2.80\times$ & $2.93\times$ & $2.99\times$\\
 & 3 & $3.26\times$ & $3.12\times$ & $3.41\times$\\
\bottomrule
\end{tabular}
\end{table}
\begin{table}[htbp]\centering
\caption{Final physical diagnostics, given as maxima over all three starts, three trained networks, and
three timing repeats. Energy, density, and length differences are taken with respect to the corresponding AM
run from the same start under the same stopping rule. Density differences are computed without aligning the fields. Rigid translations may contribute to them, so they are not an intrinsic
measure of the distance between morphologies. Incompressibility is the spatial rms of $\phi_A+\phi_B-1$.
These checks supplement the residual criterion.}
\label{tab:accuracy}
\begin{tabular}{lcccc}
\toprule
cell & max. $|\Delta F|/(nk_BT)$ & rms incomp. & rms $\Delta\phi$ & relative $\Delta L$\\
\midrule
fixed & $1.33\times10^{-6}$ & $6.37\times10^{-7}$ & $2.82\times10^{-2}$ & $0$\\
variable & $1.26\times10^{-6}$ & $6.25\times10^{-7}$ & $3.03\times10^{-2}$ & $2.56\times10^{-4}$\\
\bottomrule
\end{tabular}
\end{table}

When the box must relax, the hybrid needs $1.5$ to $2.5$ times as many solves as in the fixed box,
whereas AM needs at most about $25\%$ more. This difference lowers the variable-cell speedup.
The comparison of the two AM box updates in Table~\ref{tab:amcontrol} gives wall-time ratios
of $1.0$, $1.0$, $1.2$, and $1.0$ on the lamellar, cylinder, gyroid, and BCC systems, respectively.

\begin{table}[htbp]\centering
\caption{Per-system variable-cell results from which Table~3 of the main text is computed: the paired
quantities of Eq.~(\ref{eq:aggregation}), aggregated by medians over three
timing repeats, three starts, and three trained networks.}
\label{tab:varcellsys}
\resizebox{\linewidth}{!}{%
\begin{tabular}{llccccc}
\toprule
system $(f,\chi N)$ & morphology & AM solves & hybrid solves & box updates & solve reduction & wall-time speedup\\
\midrule
$(0.400,13.5)$ & lamellar & 43 & 18 & 9 & $2.39\times$ & $2.41\times$\\
$(0.400,22.5)$ & lamellar & 75 & 24 & 17 & $3.04\times$ & $2.72\times$\\
$(0.440,19.5)$ & lamellar & 63 & 20 & 15 & $3.14\times$ & $2.89\times$\\
$(0.480,13.5)$ & lamellar & 40 & 15 & 8 & $2.67\times$ & $2.49\times$\\
$(0.480,22.5)$ & lamellar & 75 & 26 & 20 & $3.08\times$ & $2.87\times$\\
$(0.240,22.5)$ & cylinder & 91 & 20 & 11 & $4.55\times$ & $4.17\times$\\
$(0.280,19.5)$ & cylinder & 76 & 19 & 10 & $4.00\times$ & $4.18\times$\\
$(0.280,22.5)$ & cylinder & 91 & 22 & 14 & $3.91\times$ & $3.76\times$\\
$(0.320,19.5)$ & cylinder & 76 & 22 & 13 & $3.55\times$ & $3.62\times$\\
$(0.320,22.5)$ & cylinder & 91 & 28 & 19 & $3.30\times$ & $3.17\times$\\
$(0.320,16.5)$ & gyroid & 118 & 30 & 16 & $3.83\times$ & $3.69\times$\\
$(0.320,22.5)$ & gyroid & 166 & 30 & 17 & $5.50\times$ & $5.17\times$\\
$(0.360,19.5)$ & gyroid & 138 & 25 & 14 & $5.48\times$ & $5.06\times$\\
$(0.400,16.5)$ & gyroid & 111 & 25 & 12 & $4.44\times$ & $4.44\times$\\
$(0.400,22.5)$ & gyroid & 159 & 34 & 18 & $4.68\times$ & $4.46\times$\\
$(0.190,25)$ & BCC & 102 & 40 & 25 & $2.50\times$ & $2.45\times$\\
$(0.205,25)$ & BCC & 99 & 31 & 19 & $3.19\times$ & $3.08\times$\\
$(0.210,23)$ & BCC & 93 & 33 & 20 & $2.60\times$ & $2.53\times$\\
$(0.210,25)$ & BCC & 100 & 28 & 19 & $3.23\times$ & $3.16\times$\\
$(0.235,23)$ & BCC & 96 & 27 & 18 & $3.43\times$ & $3.16\times$\\
$(0.265,19)$ & BCC & 81 & 26 & 16 & $3.24\times$ & $2.99\times$\\
$(0.265,21)$ & BCC & 89 & 26 & 17 & $3.38\times$ & $3.31\times$\\
$(0.265,25)$ & BCC & 110 & 37 & 23 & $3.14\times$ & $2.81\times$\\
\bottomrule
\end{tabular}}
\end{table}

\begin{table}[htbp]\centering
\caption{Variable-cell control of Sec.~3.3 of the main text. Two AM variants are compared: AM with the relaxed lengths in
the Anderson-mixed vector (the baseline of the main text), and AM whose box moves by the explicit
stress step of the neural stage. Both are tuned per system over the 18 settings of Sec.~\ref{app:details} and run from the
same starts with three timing repeats. Solve and wall-time ratios pair the baseline with the control at
each start (baseline over control, so values above one mean that the control is faster) and are aggregated by medians
over starts and systems. The last column is the paired wall-time speedup of the hybrid over the baseline
from the same runs as Table~3, aggregated in the same way. The baseline was tuned
and timed again for this control, so its solve counts differ slightly from those of
Table~3. Every run of both variants reaches the reference solution.}
\label{tab:amcontrol}
\resizebox{\linewidth}{!}{%
\begin{tabular}{lccccccc}
\toprule
& \multicolumn{2}{c}{AM, mixed box update} & \multicolumn{2}{c}{AM, explicit stress step} & & & \\
\cmidrule(lr){2-3}\cmidrule(lr){4-5}
morphology & solves & box updates & solves & box updates & solve ratio & wall-time ratio & hybrid speedup\\
\midrule
lamellar & 63 & 62 & 66 & 27 & $1.0\times$ & $1.0\times$ & $2.7\times$\\
cylinder & 90 & 89 & 96 & 38 & $0.9\times$ & $1.0\times$ & $3.8\times$\\
gyroid & 141 & 140 & 122 & 38 & $1.1\times$ & $1.2\times$ & $4.5\times$\\
BCC & 99 & 98 & 108 & 36.5 & $0.9\times$ & $1.0\times$ & $3.0\times$\\
\bottomrule
\end{tabular}}
\end{table}
\FloatBarrier
\section{Further Benchmark Details}\label{app:details}
This section gives the details of the results that Secs.~2.5 and~3.2 to~3.4 of the main text summarize.

\subsection{Validation coordinates and matched starts}\label{sec:bench-starts}
The BCC and FCC validation systems share the same eight $(f,\chi N)$ coordinates. Each validation
coordinate lies between neighboring training systems, inside the range covered by the training systems of its
morphology. All validation coordinates lie at the center of four training points except $(0.19,25)$,
which lies at the midpoint in $\chi N$ between two training systems, and $(0.205,25)$, which lies between
training systems at $f=0.19$, $0.20$, and $0.22$ (at $\chi N=24$ and $26$) and not at the center of its four nearest ones.

The fixed-box runs use the equilibrium box lengths of each validation system. Every run starts from the
reference fields perturbed by a newly drawn GRF with $\eta=1$ and $l_c=0.6R_0$, which gives a starting
error level of order one. Each system has three such starts, drawn with different random seeds, and the same
three starts are given to AM and to all three trained networks. In the variable-cell benchmark the starts also
perturb the relaxed box lengths, $L_a=L_{\mathrm{eq},a}e^{u_a}$, where $u_a\sim U[-0.05,0.05]$ is drawn
once for each of the three starts and shared by all systems. These strains lie inside the strain range of the
training entries. The variable-cell benchmark uses the 23 lamellar, cylinder, gyroid, and BCC systems.

\subsection{AM parameter tuning, timing, and aggregation}\label{sec:bench-timing}
All matched evaluations run on NVIDIA A40 GPUs, and the four runs from one start (AM and the three
trained networks) are executed on the same device, in alternating order over the three timing repeats. The
timers measure only the iteration loop and are read after the GPU has completed all queued operations; this
measured wall time is the iteration time. One-time setup, warm-up (untimed initial solves and network evaluations
that initialize the GPU), and AM tuning are excluded. The solver state and the network weights stay in GPU memory between runs, as in a scan in which many saddle-point searches are run in succession.

AM is tuned per system on the first start. In the fixed box there are 16 settings: history depth
$h\in\{10,20,30,60\}$ and mixing strength $\lambda\in\{0.05,0.1,0.2,0.5\}$, each with simple mixing until
the error level falls below $1.0$, after which the Anderson history is used. In the variable cell
there are 18 settings: $h\in\{20,30,60\}$, $\lambda\in\{0.05,0.1,0.2\}$, and two choices for the start of the Anderson history,
when the sum of the error level and the stress norm (the Euclidean norm of the vector of $R_0\sigma_a$ over the three
axes) falls below $0.01$ or below $1.0$. Among the settings that converge, the one with the shortest iteration time is used
for the baseline and for the AM tail after the handoff, and the same setting is reused for the other two starts. The
baseline and the tail share one AM implementation.

Two further sets of runs follow this protocol. As a control for the variable cell, AM alone is also run with
the stress step of the neural stage in place of AM's own Anderson-mixed box update; this variant is tuned over the same
18 settings. For the transfer to other grids, the reference fields are resampled spectrally to
$32^3$ and $96^3$, a new GRF with the same amplitude and correlation length is generated on each
grid, and AM is tuned per system on each grid.

Let $\tau_{psj}$ be the median iteration time over the three timing repeats
for system $p$, start $s$, and trained network $j$, and $\tau_{ps}^{\mathrm{AM}}$ the
corresponding AM value. The wall-time speedup pairs the two methods at each start,
\begin{equation}
 \rho_{psj}=\frac{\tau_{ps}^{\mathrm{AM}}}{\tau_{psj}},
 \label{eq:aggregation}
\end{equation}
and is then aggregated by successive medians. The median over the three starts and then over the
three trained networks gives the per-system speedup, and the median over the systems of one
morphology gives the per-morphology value reported in the tables. The solve
reduction, the ratio of the AM and hybrid propagator-solve counts, is computed by the same paired
procedure, and the counts are aggregated by successive medians over repeats, starts, and trained networks.
The ratio of separately aggregated median times or counts is not necessarily equal to the paired median ratio.
The ranges in the main-text benchmark tables give the range of per-system wall-time speedups within each morphology.

\subsection{Stopping rules and handoff to AM}\label{sec:bench-switch}
Both methods use the same propagator implementation and the same error level,
Eq.~(7). Fixed-box convergence requires $\el<10^{-6}$; in the variable cell the loop
terminates only when both $\el<10^{-6}$ and $\max_a|R_0\sigma_a|<10^{-5}$ over the relaxed axes.
Every residual evaluation, including the final check, counts as one solve. AM and the hybrid are limited to
2200 updates in total, and the neural stage of the hybrid ends after at most 200 of them. The network-alone
fixed-box evaluation is separately limited to 200 updates.

The contraction factor in Eq.~(15) is evaluated after every update from the first one on:
the field updates switch from the network to AM, with an empty AM history, as soon as
$r_{\mathrm{NN},i}>0.91$, and in any case after 200 neural updates. If the switch happens within the first four updates,
the neural updates are discarded and AM starts from the initial state, whose residual is already known, so such a run
costs AM alone plus the discarded updates. A later switch continues from the current state, whose residual is likewise
known, so the handoff costs no additional propagator solve in either case. The threshold $0.91$ was the average
contraction rate per update of AM in preliminary runs; the tuned AM of the benchmark contracts faster, by a median
factor of $0.85$ per update, so the test hands off somewhat later than that rate would require. If an update proposed
by the network contains infinite or undefined values, it is discarded and the run switches to AM in the same way,
from the initial state if fewer than five updates have been applied and from the current state otherwise.
The treatment of the contraction history after a box update is described in Sec.~\ref{sec:bench-box}.

For the first start, Table~\ref{tab:handoff} separates the neural updates from the AM tail for one system per
morphology and for three further systems in which one of the three networks hands off.

\begin{table}[htbp]\centering
\caption{Representative splits of runs into neural and AM-tail updates, for the first start. For each
system, the row reports the trained network whose total solve count is the median of the three
(Fig.~4 of the main text instead shows the third trained network). Solve counts are identical across timing repeats, and the speedup uses the median iteration time. The NN (network) and AM-tail columns count the field
updates of the hybrid run, and its solve count also includes the final convergence check. AM
solves are those of the tuned AM baseline from the same start. The AM setting is shared by the
baseline and the tail. The last three rows show two further BCC systems and a second FCC system. On each of them one
of the three networks hands off from this start: network 2 on the two BCC systems (17 and 13 AM-tail
updates; 33 and 34 solves) and network 1 on the FCC system (5 AM-tail updates; 21
solves). The network shown in these rows does not hand off. In total, the handoff is invoked in
28 of the 279{} start--network pairs.}
\label{tab:handoff}
\resizebox{\linewidth}{!}{%
\begin{tabular}{llccccc}
\toprule
system $(f,\chi N)$ & morphology & NN updates & AM-tail updates & hybrid solves & AM solves & wall-time speedup\\
\midrule
$(0.480,22.5)$ & lamellar & 12 & 0 & 13 & 82 & $5.5\times$\\
$(0.280,22.5)$ & cylinder & 14 & 0 & 15 & 91 & $4.8\times$\\
$(0.400,22.5)$ & gyroid & 18 & 0 & 19 & 140 & $6.5\times$\\
$(0.235,23)$ & BCC & 11 & 0 & 12 & 82 & $6.2\times$\\
$(0.235,23)$ & FCC & 10 & 0 & 11 & 89 & $7.4\times$\\
$(0.210,23)$ & BCC & 11 & 0 & 12 & 67 & $4.8\times$\\
$(0.190,25)$ & FCC & 14 & 0 & 15 & 83 & $4.7\times$\\
$(0.190,25)$ & BCC & 11 & 0 & 12 & 71 & $4.9\times$\\
\bottomrule
\end{tabular}}
\end{table}

\subsection{Starts from neighboring converged systems}\label{sec:bench-neighbor}
Table~\ref{tab:neighbor} gives the fixed-box benchmark of the main text started from the converged
solution of a neighboring system (the start used in a continuation). For each validation system, the reference fields of the nearest,
second-nearest, and third-nearest training systems of the same morphology are placed in the
validation system's box and used as the three starts; their error level is about
0.097{} instead of order one. Tuned AM is faster from this start than from the Gaussian random field (GRF) start
(28{} solves compared with 66{} on the lamellar systems, and
41.5{} solves compared with 78.5{} on the BCC systems). The network hands off
more often (82{} of 279{} pairs, including
40/72{} BCC and 32/72{} FCC pairs), and the speedup is
$1.3$--$3.2\times$; every run converges. This
smaller factor applies to a parameter scan that continues from the last solution.

\begin{table}[htbp]\centering
\caption{Fixed-box benchmark started from the converged solution of a neighboring training
system (three neighbors per validation system as the three starts); otherwise the protocol is that of
Table~2 of the main text. The columns give median solve counts of tuned AM and of the hybrid, solve reduction,
and wall-time speedup; every run converges.}
\label{tab:neighbor}
\begin{tabular}{lcccc}
\toprule
morphology & AM solves & hybrid solves & solve reduction & wall-time speedup\\
\midrule
lamellar & 28 & 15 & $1.6\times$ & $1.3\times$\\
cylinder & 45 & 12 & $3.8\times$ & $3.2\times$\\
gyroid & 63 & 17 & $3.7\times$ & $3.0\times$\\
BCC & 41.5 & 21.5 & $2.1\times$ & $1.8\times$\\
FCC & 47 & 16 & $2.9\times$ & $2.5\times$\\
\bottomrule
\end{tabular}
\end{table}

\subsection{Variable-cell update parameters}\label{sec:bench-box}
The stress in Eq.~(9) of the main text is the generalized force conjugate to $L_a$, in inverse-length units, rather than the free-energy density derivative with respect to strain. The dimensionless quantity used in the update and stopping rule is $R_0\sigma_a$; the equilibrium condition is that each relaxed component vanishes.

Both methods evaluate the stress analytically from the propagators of every solve \cite{21Beardsley_Matsen_JCP},
which needs no additional solve but raises the cost of a solve on an NVIDIA A40 GPU from about $100$ to
about $150$ ms. The relaxed lengths are the length along the layer normal for
lamellae, the two lengths perpendicular to the cylinder axis, and all three lengths for the
cubic morphologies; the others are held fixed for both methods.

The gain $C$ in Eq.~(10) is the inverse box stiffness of the morphology, measured in
preliminary runs: $R_0/2$ for lamellae, $7R_0/3$ for cylinders, and $7R_0$ for the cubic morphologies.
The box update is applied in the same iteration as a neural field update, without an additional solve,
when $\el<10^{-2}$ and $\max_a|R_0\sigma_a|>10^{-5}$, because the stress of a state far from the saddle point does
not reliably measure the box error. Variable-cell AM, used for the baseline and for the AM tail, treats the
relaxed lengths as further components of the Anderson-mixed vector with the negative stress as their residual,
so its box is updated by the same history-based scheme as its fields. The relative change of each length is
limited to $\pm10\%$ per update.

In the variable-cell benchmark of the main text the per-axis multiplier $d_a$ of the box update
starts at one. When the stress on an axis changes sign between consecutive box updates, the box
has overshot on that axis, and $d_a$ is halved. At every update at which the sign is unchanged, $d_a$ is multiplied by
$1.5$, up to a maximum of one. The window over which the handoff test measures the contraction rate is reset
after every box update, because a box update changes the saddle-point problem for the fields. The test needs two error
levels measured at the same box, so it is not applied while the box is updated at every iteration (the neural stage then
ends by convergence or by the cap of 200 updates), and it resumes once two consecutive updates have been made at an
unchanged box. Variable-cell AM starts its Anderson history when the sum of $\el$ and the stress norm falls below the tuned threshold ($0.01$ or $1.0$).

\subsection{Tetragonal deformation of FCC}\label{sec:bench-fcc}
At the eight FCC coordinates the cubic FCC structure is metastable. Its free energy lies above that
of BCC by $3\times10^{-4}$ to $2\times10^{-3}\,k_BT$ per chain. Along the volume-preserving tetragonal
path that deforms the FCC cell into the BCC cell, the free energy rises by less than
$10^{-4}\,k_BT$ per chain before it falls. The barrier lies at a tetragonal strain $\zeta$ of only $0.01$ to $0.04$, where $\zeta$ parameterizes the path by
the box lengths $L_0(e^{-2\zeta},e^{\zeta},e^{\zeta})$, $L_0$ is the cubic cell length, and the BCC cell is at $\zeta=\ln2/6\approx0.12$. The box
perturbation of the variable-cell starts has a component along this path of up to about $0.02$. In a trial of the variable-cell protocol on the eight FCC systems, AM returns to the cubic reference
from 12 of its 24 starts; from the other 12 it stops at the barrier, where the stress vanishes and one box
length is $1$ to $5\%$ away from its cubic value. The hybrid, whose box updates are larger, returns to
the cubic reference in 42 of the 72 start--network pairs (eight systems, three starts, three trained
networks), stops at the barrier in four, and reaches the BCC solution in 26. Because the two methods then reach different
solutions, a paired timing has no meaning, and FCC is reported for the fixed box only.

\subsection{Grid resolution, handoffs, and inference cost}\label{sec:bench-grid}
The $64^3$ rows of Table~4 of the main text repeat the same runs as the fixed-box benchmark.
The grid-transfer calculations keep the physical box lengths unchanged. At $96^3$ the handoff is invoked
somewhat more often than at $64^3$ (44{} compared with 28{} of the 279 start--network
pairs), almost entirely on the sphere systems (BCC 24/72{} compared with 11/72{}
pairs and FCC 17/72{} compared with 12/72{}), and the FCC speedup falls the most,
from $6.1\times$ to $5.2\times$. The network update adds about
18\% to the time of a solve at $96^3$, about the same fraction as at $64^3$
(17\%), so, with nearly the same solve counts, the wall-time speedup is largely preserved on the
finer grid.

At $32^3$ the network slows enough to trigger the handoff from most cylinder and gyroid starts
(43/45{} cylinder and 41/45{} gyroid start--network pairs,
compared with 0/45{} and 5/45{} at $64^3$), and the AM tail raises
the hybrid solve count.

At $32^3$ tuned AM needs more solves than at $64^3$ on the cylinder and gyroid systems
(183{} and 181{} compared with 90{} and
121). The additional solves occur in the last two decades (factors of ten) of the error level, and
only on the systems whose interfaces are resolved by a few spacings of the coarse grid. We measure the interfacial width of the reference solution as the full range of $\phi_B$ divided
by its largest gradient. At $32^3$ it spans only $2$ to $3.5$ grid spacings on nine systems: the five
cylinder systems, the three gyroid systems at $\chi N\ge19.5$, and the FCC system at $(0.265,25)$,
whose larger cell makes its spacing coarser than that of BCC at the same coordinates. On these nine
systems tuned AM needs $1.3$ to $3$ times as many solves as on the $64^3$ grid, its solve count varies more
across the three starts, and the setting tuned on the first start is no longer the fastest for the
other two starts. On the systems with four or more
spacings per interface, which include all lamellar and BCC systems, its solve counts are unchanged.

The extra AM solves compensate for part of the hybrid's additional solves, so the solve reduction is
$2.1\times$ and $2.7\times$. A solve takes 16{}\,ms at $32^3$
compared with 104{}\,ms at $64^3$, whereas the forward pass of the network becomes shorter by a smaller
factor than the solve, so the update adds about 52\% to the time of a solve. With the handoff
every run converges, and the hybrid retains a wall-time speedup of $2.0\times$ or more.

\subsection{Ordered seeds in fixed and variable cells}\label{sec:bench-seeds}
Two benchmarks of the main text start from the \emph{ordered seed field} of the morphology, the
pattern of the lowest-order cosine modes with which the training references were generated. The pattern $\psi$
is normalized to unit standard deviation and scaled to $w_A=\chi N(1-f)\,\psi$ and $w_B=-\chi N f\,\psi$,
a scale comparable to that of a converged field. The sign is chosen so that the minority block occupies the lattice
sites of the sphere morphologies. It contains no information about the reference solution beyond the morphology, and
its error level at the start is $0.4$ (lamellar) to $1.5$ (FCC).

The first block of Table~\ref{tab:seed} repeats the fixed-box benchmark of the main text from this
seed field (the start of a calculation for which no converged solution exists yet), with AM tuned
per system on this start. On the cylinder and gyroid systems the network lowers the error level almost to the tolerance in most pairs, as in the runs from the GRF start, and hands off in 5/15{} and
8/15{} pairs of system and network; in 4 and 7 of these pairs the network does not contract the error within the first four updates, the handoff
fires early, and the run restarts as AM alone from the seed. Where the network converges it needs 23{} and 19{} updates
instead of about 14, and tuned AM needs only 72{} solves from the gyroid seed. The
speedups are therefore $2.5\times$ and $1.9\times$. On the lamellar systems AM needs only
30{} solves, the network stalls at $\el\approx5\times10^{-6}$ in 4/15{} pairs,
and the hybrid speedup is $1.5\times$. On the sphere systems the network alone does not produce the ordered pattern, and the handoff is invoked in every pair
(24/24{} and 24/24{}). In 18 BCC and 9 FCC pairs the network does not contract the error within the first four updates, the handoff
fires early, and the run restarts as AM alone from the seed; in the other pairs the network lowers the
error level only to about $9\times10^{-1}$ and $3\times10^{-4}$ before the handoff. Every pair converges (24/24{} and
24/24{}). Tuned AM converges from the sphere
seeds in 55{} and 75{} solves, and the hybrid speedups are $1.0\times$ and
$1.0\times$: on the BCC systems the hybrid needs about as many solves as AM (56{} compared with
55), and on the FCC systems it needs fewer (61.5{} compared with 75) but its network updates
cost as much time as they save. Started from
the seed field, the hybrid is $2.5\times$ faster than tuned AM on the cylinder, $1.9\times$ on the gyroid, and
$1.5\times$ on the lamellar systems, and not faster on the sphere systems.

The variable-cell benchmark of the main text was also run from the seed field with the box set to the initial guess
used when the reference solutions were generated; this is the start of a calculation for which neither a converged field nor an
equilibrium box exists yet. The initial boxes are a cubic box with edge length $1.6R_0$ for the lamellar
systems, the rectangular cell of the hexagonal lattice with $L_x=1.60R_0+0.035R_0(\chi N-20)$ and $L_y=\sqrt{3}L_x$ for the
cylinder systems, and cubic boxes with edge lengths $3.6R_0$ and $1.85R_0$ for the gyroid and BCC
systems; they differ from the reference lengths by $4$ to $7\%$ (median
per morphology). There is one start per system and three timing repeats, and AM is tuned per
system from this start. The second block of Table~\ref{tab:seed} gives the result. On the lamellar,
cylinder, and gyroid systems the hybrid reaches the reference solution in every pair of system
and network, and it hands off in 2/15, 6/15, and 9/15{}
pairs. Its speedups are $1.3\times$, $3.9\times$, and
$1.8\times$. The cylinder speedup is higher than from the fixed-box seed start because AM needs
more solves when the box must also move, whereas the network needs about as many updates as from
the GRF start. Tuned AM reaches the reference on all 15 systems. On the BCC systems AM reaches the reference from the seed in
63{} solves; the hybrid needs 64{} solves in the
21/24{} pairs in which it reaches the reference, and its speedup is
$1.0\times$. In 18 of the 24 BCC pairs the first network update does not contract the error (in 14 of them it raises the error level
above one); the handoff then fires at once, the run restarts as AM alone from the seed, and these runs reach the reference. On one system,
$(0.265,25)$, the networks contract the error for 9 to 11 updates before the handoff, and the AM tail then lets the box lengths
diverge: 2{} pairs end with infinite or undefined values, and 1{} pair reaches the
iteration limit.

\begin{table}[htbp]\centering
\caption{Benchmarks from the ordered seed field of the morphology, one start
per system and three timing repeats: with the box fixed at the reference lengths (first block) and in
the variable cell from the initial box used when the reference solutions were generated (second block, where a run is considered converged
when both tolerances are satisfied and every relaxed length lies within $1\%$ of the reference box).
AM converged: the number of systems for which tuned AM converges. Hybrid converged and handoff: the numbers of pairs of system and trained network in
which the hybrid converges and in which it hands off to AM. AM solves and hybrid solves: median solve counts of AM (over the
systems for which it converges) and of the hybrid. Wall-time speedup: computed per system by pairing the hybrid with AM, using only the systems for which AM
converges and the networks that converge for them, and then aggregated by the median over systems. AM is tuned per
system from the seed start.}
\label{tab:seed}
\resizebox{\linewidth}{!}{%
\begin{tabular}{llcccccc}
\toprule
cell & morphology & AM converged & hybrid converged & handoff & AM solves & hybrid solves & wall-time speedup\\
\midrule
fixed box & lamellar & 5/5 & 15/15 & 4/15 & 30 & 16 & $1.5\times$\\
 & cylinder & 5/5 & 15/15 & 5/15 & 104 & 42 & $2.5\times$\\
 & gyroid & 5/5 & 15/15 & 8/15 & 72 & 28 & $1.9\times$\\
 & BCC & 8/8 & 24/24 & 24/24 & 55 & 56 & $1.0\times$\\
 & FCC & 8/8 & 24/24 & 24/24 & 75 & 61.5 & $1.0\times$\\
\midrule
variable cell & lamellar & 5/5 & 15/15 & 2/15 & 34 & 22 & $1.3\times$\\
 & cylinder & 5/5 & 15/15 & 6/15 & 147 & 37 & $3.9\times$\\
 & gyroid & 5/5 & 15/15 & 9/15 & 68 & 33 & $1.8\times$\\
 & BCC & 8/8 & 21/24 & 22/24 & 63 & 64 & $1.0\times$\\
\bottomrule
\end{tabular}}
\end{table}

\subsection{Test on the untrained Fddd morphology}\label{sec:bench-fddd}
On the Fddd morphology, an orthorhombic network structure absent from the training set, we tested
$(f,\chi N)=(0.43,14)$ in the fixed box from three GRF starts and compared the methods by solve counts.
In eight of the nine start--network pairs the handoff fires within the first four updates, the run restarts as
AM alone, and the cost is one to four extra solves. In the ninth pair the handoff fires at the fifth update
and the hybrid needs $12\%$ more solves than tuned AM. None of the nine hybrid runs reduces the
number of propagator solves relative to tuned AM.
\FloatBarrier
\section{Training Data Variants and Gauge Fixing}\label{app:datavariants}
The network-alone median update counts in Table~1 of the main text are
computed over runs that reach $\el<10^{-6}$ within 200 updates. Each training variant is
evaluated on three GRF-perturbed starts for each of 31 systems, with three independently
trained networks, giving $31\times3\times3=279$ runs per variant.
The comparisons below vary the training samples or the target definition while retaining
on-policy rollouts in the second stage.

The networks of the main text are trained on offline samples of three types (perturbed saddle
points, the solutions of the same system at another box, and the solutions of another system of
the same morphology), and on rollouts that start in the same way
(Secs.~2.2 and~2.4 of the main text). To separate the effects of the two groups of samples (perturbed saddle points, and the solutions of other entries), we trained two further sets of three networks with the
same architecture, schedule, and seeds. One set was trained only on perturbed saddle points (offline samples of Type~1, and
rollouts that start from the entry's own saddle point), and the other set only on the solutions of other entries (offline samples of Types~2 and~3, and rollouts that start from other solutions). Each single-group set
therefore draws its offline minibatches from $30{,}597$ samples, and the networks of the main
text draw theirs from all $61{,}194$, so the comparison changes the group of samples and the number of available samples together.
Table~\ref{tab:datavariants} compares the three sets in the network-alone evaluation and in the matched fixed-box
benchmark of the main text, from the GRF start of that benchmark and from a \emph{neighbor start}, the converged solution of a neighboring
training system, defined as in Sec.~\ref{app:details} (Table~\ref{tab:neighbor}); the protocol is otherwise that of the main text, with AM tuned per
system from these starts.

The set trained on perturbed saddle points alone converges without AM in 274/279{}
runs and achieves speedups of $3.6$--$5.9\times$ from the GRF start,
with 65/279{} handoffs. From a neighboring solution, however, it is not faster than
tuned AM on the lamellar and sphere systems ($0.7\times$,
$0.9\times$, and $1.0\times$). The error it
has learned to remove is random, whereas the difference between two solutions follows the pattern (a shift and a change of shape of the interfaces), and that difference is
removed slowly. The set trained on other solutions alone behaves in the opposite way. From a neighboring
solution it is faster than AM on every morphology ($1.5\times$ to
$2.7\times$), but without AM it converges in only 200/279{} runs,
because fewer than $0.1\%$ of its samples have an error level below $10^{-3}$, compared with half of the samples of the perturbed set.
From the GRF start its speedups on the cylinder and gyroid systems fall to $2.4\times$ and
$4.0\times$. The networks of the main text retain the speedup of the first group from the GRF
start ($4.4$--$6.1\times$ with 28/279{} handoffs, and
279/279{} runs without AM)
and most of the speedup of the second group from the neighbor start ($1.3\times$ to
$3.2\times$).

\begin{table}[htbp]\centering
\caption{Three sets of three networks that differ only in the training data: all three types of
offline samples and rollouts started from all three types (the networks of the main text), perturbed saddle points only,
and the solutions of other entries only. Alone (network-alone evaluation): the number of the 279 runs (31 systems, three starts per system, three networks) that reach $\el<10^{-6}$ within
200 updates, and their median update count. GRF start: the fixed-box benchmark of
the main text. Neighbor start: the same benchmark started from the converged solutions of the three
nearest training systems of the same morphology. Handoff pairs count the pairs of start and
network, out of 45 or 72, in which the run was handed off to AM.}
\label{tab:datavariants}
\resizebox{\linewidth}{!}{%
\begin{tabular}{llcccccc}
\toprule
& & \multicolumn{2}{c}{alone} & \multicolumn{2}{c}{GRF start} & \multicolumn{2}{c}{neighbor start}\\
\cmidrule(lr){3-4}\cmidrule(lr){5-6}\cmidrule(lr){7-8}
training data & morphology & converged & median updates & wall-time speedup & handoff pairs & wall-time speedup & handoff pairs\\
\midrule
all three types (main text) & lamellar & 45/45 & 12 & $4.4\times$ & 0/45 & $1.3\times$ & 9/45\\
 & cylinder & 45/45 & 14 & $4.9\times$ & 0/45 & $3.2\times$ & 0/45\\
 & gyroid & 45/45 & 15 & $5.7\times$ & 5/45 & $3.0\times$ & 1/45\\
 & BCC & 72/72 & 11 & $5.5\times$ & 11/72 & $1.8\times$ & 40/72\\
 & FCC & 72/72 & 11 & $6.1\times$ & 12/72 & $2.5\times$ & 32/72\\
\midrule
perturbed saddle points only & lamellar & 45/45 & 14 & $3.6\times$ & 2/45 & $0.7\times$ & 36/45\\
 & cylinder & 45/45 & 12 & $5.9\times$ & 0/45 & $1.9\times$ & 10/45\\
 & gyroid & 40/45 & 15 & $5.6\times$ & 16/45 & $2.5\times$ & 14/45\\
 & BCC & 72/72 & 13 & $4.0\times$ & 23/72 & $0.9\times$ & 64/72\\
 & FCC & 72/72 & 12 & $5.9\times$ & 24/72 & $1.0\times$ & 58/72\\
\midrule
solutions of other entries only & lamellar & 42/45 & 11.5 & $4.9\times$ & 7/45 & $2.0\times$ & 5/45\\
 & cylinder & 21/45 & 24 & $2.4\times$ & 27/45 & $1.5\times$ & 21/45\\
 & gyroid & 3/45 & 19 & $4.0\times$ & 42/45 & $2.7\times$ & 30/45\\
 & BCC & 65/72 & 12 & $4.8\times$ & 11/72 & $1.9\times$ & 36/72\\
 & FCC & 69/72 & 13 & $4.9\times$ & 13/72 & $2.3\times$ & 27/72\\
\bottomrule
\end{tabular}}
\end{table}

Finally, one network was trained on the data of the main text but without the gauge fixing of
Sec.~2.2: the offline and rollout targets are the raw corrections $\weq-w$ toward the
entry's saddle point. Everything else, including the
random seeds, is the same as for the first network of the main text. Compared with that network, it converges without AM in
49 of the 93 runs (three starts on 31 systems) instead of all 93, with a median of 49 updates instead
of 11 to 16. From the GRF start its fixed-box wall-time speedups are lower on every morphology (lamellar $1.4\times$ instead of $4.7\times$,
cylinder $1.5\times$ instead of $5.0\times$, gyroid $3.8\times$ instead of $6.0\times$, BCC $1.5\times$ instead of $5.5\times$, and FCC $1.9\times$ instead of $6.2\times$), and the handoff
is invoked in 79 of the 93 start--network pairs instead of 10. In variable-cell calculations its speedups are
lamellar $2.2\times$ instead of $2.7\times$, cylinder $1.5\times$ instead of $3.5\times$, gyroid $4.2\times$ instead of $4.5\times$, and BCC $1.6\times$ instead of $2.8\times$ (handoff in 51 of 69 pairs instead of 8). From
the neighbor start they are lamellar $1.0\times$ instead of $1.7\times$, cylinder $2.1\times$ instead of $3.3\times$, gyroid $2.7\times$ instead of $3.0\times$, BCC $1.1\times$ instead of $1.6\times$, and FCC $1.9\times$ instead of $2.7\times$. Every hybrid run
nevertheless converges, because AM continues the iteration, but without the projection the training targets along a rollout
are inconsistent, the network alone reaches the tolerance in only half of the runs, and most of the
acceleration is lost.

Table~\ref{tab:contraction} shows at which error levels the sets differ in an earlier
comparison of the two groups of training samples. The mixed networks in this comparison
sampled the two groups with equal probability, whereas the final networks of the main text
sample each of the three types with equal probability. It lists, by decade of
the error level, the median, taken over all neural updates of the fixed-box runs, of the factor by which one network update
reduces $\el$. From the GRF start the perturbed-only networks remove almost the
whole error in the first updates (0.06{} per update above $10^{-1}$), and even in the last decade before the tolerance
they reduce the error level by a factor of 0.60{} per update. From the
neighbor start, by contrast, the factor is 0.77{} in the first decade,
0.55{} or more in the intermediate decades, and 0.75{} in the last. With the samples from other solutions, the contraction at the larger error levels (the upper decades) from
the neighbor start is strong again (0.15{} and 0.17{} above $10^{-1}$,
compared with 0.77{} without them), though not quite as strong as from the GRF start
(0.10{} for the mixed networks in this earlier comparison). The mixed networks are the only set
that also contracts faster than the other two sets in the decade between $10^{-4}$ and $10^{-5}$ (0.55{} compared with
0.69{} and 0.72). In the last decade the contraction factor is between
0.75{} and 0.78{} for every set from the neighbor start, and
the handoff, when it occurs, occurs in this decade. From the GRF start the mixed networks contract a little more slowly in the first two
decades than the perturbed-only networks (0.10{} and 0.19{} compared with
0.06{} and 0.13). Below $10^{-2}$ they contract faster in every
decade (0.45{} and 0.53{} compared with 0.50{} and
0.60{} in the last two).

\begin{table}[htbp]\centering
\caption{Median factor by which one network update reduces the error level, by decade of the
error level at which the update is made, over all neural updates of the fixed-box benchmark runs
(first timing repeat, three networks per set, all 31 systems), for the earlier comparison described above from the GRF start and the neighbor start; the set trained on other
solutions alone is shown from the neighbor start only.}
\label{tab:contraction}
\begin{tabular}{lccccc}
\toprule
& \multicolumn{2}{c}{perturbed saddle points} & other solutions & \multicolumn{2}{c}{both (earlier comparison)}\\
\cmidrule(lr){2-3}\cmidrule(lr){4-4}\cmidrule(lr){5-6}
error level & GRF & neighbor & neighbor & GRF & neighbor\\
\midrule
$10^{0}$ to $10^{-1}$ & 0.06 & 0.77 & 0.15 & 0.10 & 0.17\\
$10^{-1}$ to $10^{-2}$ & 0.13 & 0.60 & 0.20 & 0.19 & 0.26\\
$10^{-2}$ to $10^{-3}$ & 0.33 & 0.55 & 0.33 & 0.31 & 0.34\\
$10^{-3}$ to $10^{-4}$ & 0.40 & 0.63 & 0.41 & 0.34 & 0.39\\
$10^{-4}$ to $10^{-5}$ & 0.50 & 0.72 & 0.69 & 0.45 & 0.55\\
$10^{-5}$ to $10^{-6}$ & 0.60 & 0.75 & 0.77 & 0.53 & 0.78\\
\bottomrule
\end{tabular}
\end{table}
\FloatBarrier
\section{Training Details}\label{app:trainingdetails}
\begin{figure}[htbp]\centering
\includegraphics[width=\linewidth]{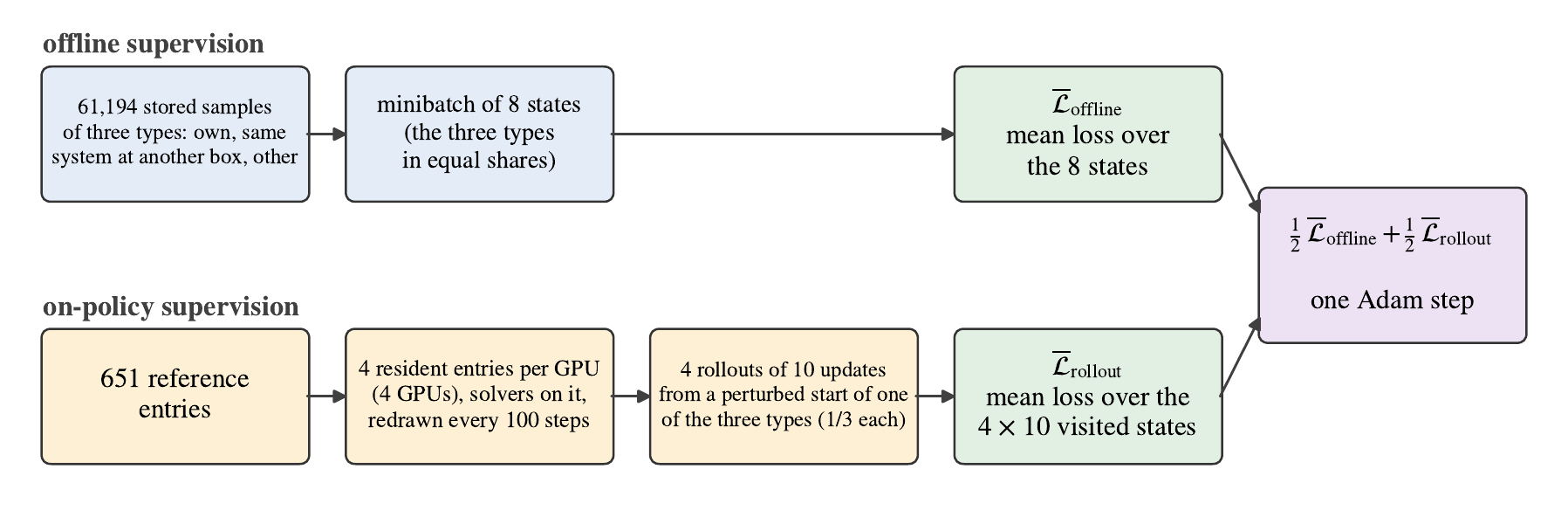}
\caption{One optimizer step of the combined training stage. The offline term evaluates the
loss on a minibatch of eight stored samples, each drawn from the three types with equal probability. The rollout term uses, on each of four GPUs, a resident
set of four reference entries whose propagator solvers stay on the GPU; a new set is drawn every 100
steps. Each of the four rollouts per step draws one resident entry of its GPU (with replacement),
perturbs a starting field of one of the three types, drawn in equal shares (the entry's own saddle point,
the same system's saddle point at another box, or another system's saddle point), and iterates the
network for ten updates. The loss is
evaluated at each of the ten pre-update states with that state's gauge-fixed correction as the target. The two terms
are averaged with equal weight before the Adam update.}
\label{fig:train}
\end{figure}

Figure~\ref{fig:train} shows one optimizer step of the combined training stage of the main text.
The step is split over four GPUs, each of which processes one rollout and two of the eight offline
samples; their gradients are averaged, so the update is that of a single step with the full
batch. Because each reference entry needs its own propagator solver on the GPU, only four of the
$651$ entries are kept on each GPU at a time, and the rollout on that GPU draws from this set.
Every $100$ optimizer steps the resident sets are discarded and new sets are drawn at random, so the GPU memory
use stays limited while the rollouts still cover the whole training set. On four NVIDIA A10 GPUs the
offline stage takes about 2 hours and the combined stage takes about 9 hours.

Each optimizer step of the combined stage runs four rollouts, requiring $40$ propagator solves in total.
All ten rollout states use the same reference entry and its fixed box. The final field $w^{(10)}$
is produced but does not require an additional residual evaluation for the ten training samples. The ten
pre-update fields $w^{(0)},\ldots,w^{(9)}$ of each rollout become separate training examples:
one solve gives the residual, the gauge-fixed target is computed from the stored saddle point,
and the network receives the same pattern and scale targets as an offline sample. No gradient
is passed between updates, so training does not backpropagate through the trajectory.
The loss gradient trains the prediction at each sampled state without differentiating through
the preceding updates or the propagator solve. The target scale is the standard deviation of
the gauge-fixed correction and is distinct from the input residual scale $s_K$ of
Eq.~(12) of the main text.

Because the rollouts draw reference entries uniformly at random, the share of rollout training
examples that a morphology receives is proportional to its system count, and these counts
are comparable, $13$ to $21$ per morphology. In both training stages, a gradient whose norm
exceeds one is rescaled to unit norm, and a step whose gradient contains infinite or undefined
values is skipped. The offline-extended control starts from the weights at the end of offline
pre-training, uses the learning-rate schedule of the combined stage and its offline minibatch
size of eight, and runs for another $10{,}000$ steps without rollouts.

The offline samples are stored in half precision: the perturbed fields, their residuals, and the
gauge-fixed corrections are stored directly, without rescaling, and the per-sample scale of the correction is kept in double
precision. For the smallest perturbations the stored residual and correction fall into the
subnormal range of the format. About $30\%$ of the Type~1 corrections, and $15\%$ of all stored corrections, have a scale below
$6\times10^{-5}$, and at the first percentile of the scale, $10^{-6}$, the rounding adds a
relative error of about $2\%$ to the stored pattern. This error is small compared with the regression error of the
network. Rollout fields and targets are computed in double precision, and the network itself runs
in single precision.

\FloatBarrier
\clearpage
\bibliographystyle{unsrt}
\bibliography{references}